\pdfoutput=1
\documentclass[sigconf,nonacm,screen]{acmart}

\usepackage{xspace}
\usepackage{enumitem}
\usepackage{placeins}
\usepackage{seqsplit}
\usepackage{listings}
\usepackage{tabularx}
\usepackage{tcolorbox}
\tcbuselibrary{breakable,skins}
\definecolor{promptblue}{HTML}{2C5F8A}
\definecolor{promptsysbg}{HTML}{E3F2FD}
\definecolor{promptinputbg}{HTML}{FFF8E1}
\definecolor{promptoutbg}{HTML}{E8F5E9}
\newtcolorbox{promptcard}[1]{
  enhanced,
  colback=white, colframe=promptblue,
  title={#1}, fonttitle=\bfseries\small,
  boxrule=0.5pt, arc=2pt,
  left=4pt, right=4pt, top=3pt, bottom=3pt,
  attach boxed title to top left={xshift=4pt,yshift=-3pt},
  boxed title style={colback=promptblue, arc=1pt, boxrule=0pt}
}
\newtcolorbox{promptseg}[1]{
  enhanced, colback=#1, frame hidden, boxrule=0pt, arc=1pt,
  left=3pt, right=3pt, top=2pt, bottom=2pt, boxsep=0pt,
  before skip=2pt, after skip=0pt,
  before upper={\raggedright}
}

\newcommand{\code}[1]{\texttt{\seqsplit{#1}}}

\AtBeginDocument{%
  }

\newcommand{\tool}{\textit{SliceTune}\xspace}
\newcommand{\featuremark}[1]{\raisebox{\dimexpr0.5ex-0.5\height\relax}{\includegraphics[height=0.72em]{figures/interface-symbols/#1.pdf}}}
\newcommand{\feedbackicon}[1]{\raisebox{\dimexpr0.5ex-0.5\height\relax}{\includegraphics[height=0.95em]{figures/interface-symbols/#1.pdf}}}
\newcommand{\conditionmark}[1]{\raisebox{\dimexpr0.5ex-0.5\height\relax}{\includegraphics[height=0.6em]{figures/interface-symbols/condition-#1.pdf}}}

\definecolor{semanticqualityfg}{HTML}{765540}
\definecolor{semanticqualitybg}{HTML}{EFEBE8}
\definecolor{semanticcoveragefg}{HTML}{0C646A}
\definecolor{semanticcoveragebg}{HTML}{E2ECED}
\definecolor{semanticcontextfg}{HTML}{2E5E7A}
\definecolor{semanticcontextbg}{HTML}{E6ECEF}
\definecolor{semanticintentfg}{HTML}{376946}
\definecolor{semanticintentbg}{HTML}{E7EDE9}
\definecolor{semanticgraphfg}{HTML}{326381}
\definecolor{semanticgraphbg}{HTML}{E6ECF0}
\definecolor{semanticmatrixfg}{HTML}{89591E}
\definecolor{semanticmatrixbg}{HTML}{F1EBE4}
\definecolor{semanticdetailfg}{HTML}{89591E}
\definecolor{semanticdetailbg}{HTML}{F1EBE4}
\definecolor{semanticinsightfg}{HTML}{744888}
\definecolor{semanticinsightbg}{HTML}{EEE9F1}
\definecolor{semanticplanfg}{HTML}{744888}
\definecolor{semanticplanbg}{HTML}{EEE9F1}
\DeclareRobustCommand{\semanticlabel}[2]{%
  \texorpdfstring{\begingroup\setlength{\fboxsep}{0.7pt}%
  \colorbox{semantic#1bg}{\textcolor{semantic#1fg}{%
    \raisebox{\dimexpr0.5ex-0.5\height\relax}{\includegraphics[height=0.82em]{figures/semantic-labels/#1.pdf}}\kern0.18em\textit{#2}}}%
  \endgroup}{#2}%
}

\graphicspath{{figures/}}

\begin{document}

\title{\tool: Supporting Interactive Intent-Guided Slice Finding for Model Validation}

\author{Yu He}
\affiliation{%
  \institution{Nanjing University}
  \city{Nanjing}
  \country{China}
}
\email{yu\_he@smail.nju.edu.cn}

\author{Wenchao Li}
\affiliation{%
  \institution{The Hong Kong University of Science and Technology}
  \city{Hong Kong SAR}
  \country{China}
}
\email{wenc.li@outlook.com}

\author{Yeshuang Wu}
\affiliation{%
  \institution{Nanjing Audit University}
  \city{Nanjing}
  \country{China}
}
\email{we86760@gmail.com}

\author{Ke Xu}
\authornote{Corresponding author}
\affiliation{%
  \institution{Nanjing University}
  \city{Nanjing}
  \country{China}
}
\email{xuke@nju.edu.cn}

\renewcommand{\shortauthors}{He et al.}

\begin{abstract}
Model validation supports reliable ML deployment by identifying model failures and informing model improvement.
Yet the many possible slices make manual inspection impractical.
Some interactive systems combine automated discovery with visual exploration to ease this burden.
However, candidate generation largely follows model and data signals, leaving practitioners to judge relevance afterward with limited support for using validation concerns to steer discovery.
To address this gap, we present \tool{}, which helps practitioners inspect and refine mappings from their validation intents to interpretable data attributes.
A \textit{Feature Graph} uses these mappings and user feedback to guide slice discovery, while coordinated visual evidence supports diagnosis and repair planning.
A controlled study with 14 participants showed more confirmed slices spanning more attributes than the baseline in equal time.
Three classification cases demonstrated targeted metric improvements following data interventions, while interviews with three experts highlighted the connection between validation concerns, diagnostic evidence, and repair planning.

\end{abstract}

\ccsdesc[500]{Human-centered computing~Interactive systems and tools}
\ccsdesc[300]{Computing methodologies~Machine learning}

\keywords{Model validation, Slice-based evaluation, Interactive machine learning, Human-AI interaction, Human-in-the-loop}

\begin{teaserfigure}
  \centering
  \includegraphics[width=\textwidth]{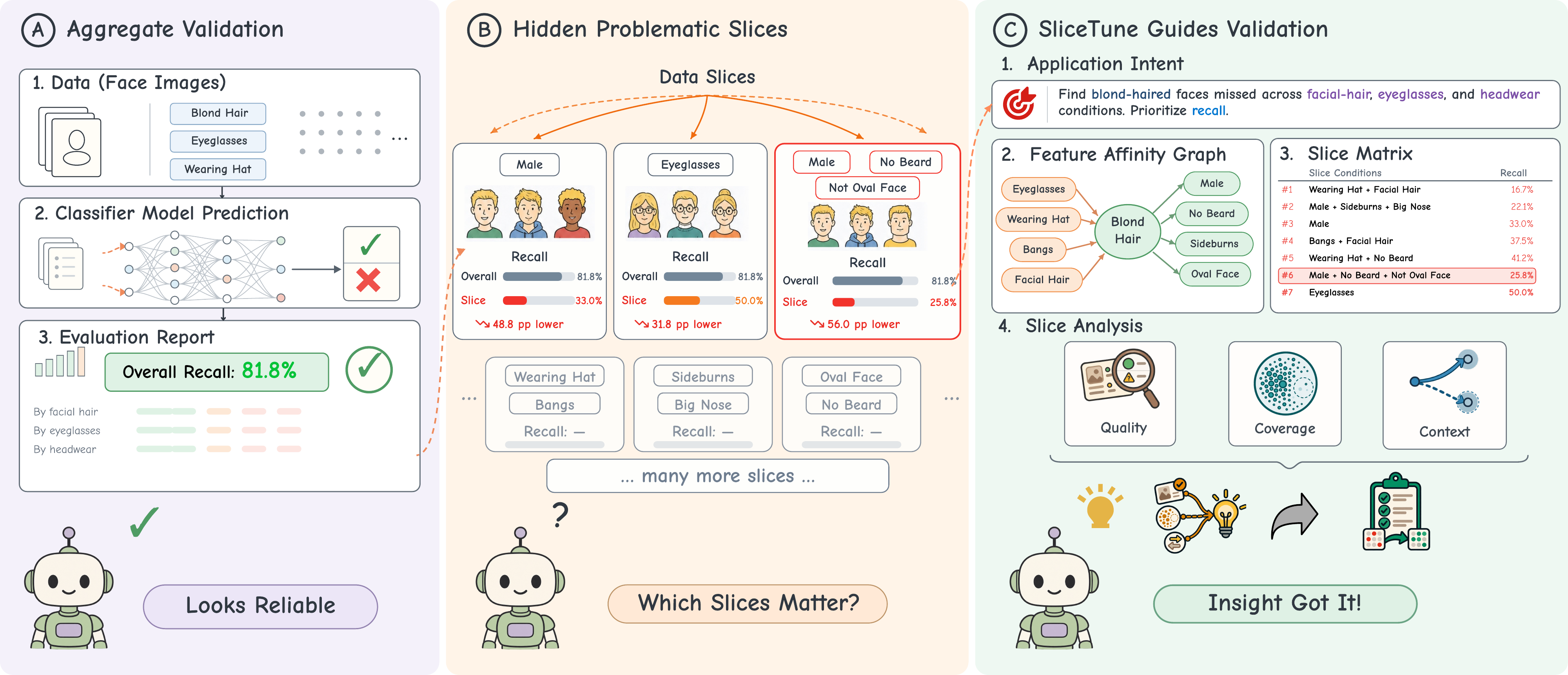}
  \caption{Challenges in model validation and how \tool addresses them.
  (A) Aggregate validation may conceal problematic slices.
  (B) Open-ended slice finding surfaces many candidate slices, making crucial slices difficult to identify.
  (C) \tool uses application intent to prioritize problematic slices, analyze them, synthesize insights, and derive repair plans.}
  \Description{A three-panel illustration of challenges in model validation and how SliceTune addresses them.
  Panel A shows a facial-attribute classifier with high aggregate recall despite performance differences across data slices.
  Panel B shows numerous candidate slices formed from combinations of facial attributes, several with substantially lower recall, leaving a practitioner uncertain about which failures matter.
  Panel C shows SliceTune grounding application intent, identifying relevant features, ranking problematic slices, analyzing them from Quality, Coverage, and Context perspectives, and synthesizing the resulting evidence into insights and repair plans.}
  \label{fig:teaser}
\end{teaserfigure}

\maketitle

\section{Introduction}
\label{sec:introduction}

Model validation is increasingly essential for assessing whether ML models can perform their intended tasks and remain reliable in real-world deployment~\cite{breck2017mltestscore}.
A common validation approach is to use aggregate metrics to summarize model performance.
Yet aggregate metrics may indicate strong overall performance even when important failure modes emerge within particular \textit{data slices}, i.e., groups of data instances that share common characteristics~\cite{mitchell2019modelcards,oakdenrayner2020hiddenstratification}.
Slice-based analysis provides a finer-grained view of such failures, but combinations of data attributes and their values create an exponentially large space of candidate slices~\cite{chung2019slicefinder,sagadeeva2021sliceline}.
Exhaustively examining this space is therefore impractical.
In practice, model validation is necessarily selective: ML teams must determine which slices warrant detailed attention for a particular validation task.
By focusing on such slices, model developers can better understand model behavior and make more informed decisions about model improvement and deployment~\cite{chung2019slicefinder,zhang2023sliceteller}.

Determining which slices warrant attention is not solely an algorithmic search problem.
An underperforming slice defined by complex condition combinations may be difficult to interpret because its conditions obscure the scenario it represents~\cite{chung2019slicefinder}.
Even when a slice is clearly interpretable, the represented scenario may not warrant attention in the intended deployment~\cite{cabrera2023zeno}.
Thus, the value of a slice for model validation depends not only on its model performance or statistical properties, but also on its relevance to what practitioners are currently trying to validate.
We use \textit{validation intent} to refer to such a high-level concern about model behavior in a deployment-relevant scenario.
From this perspective, slice-based model validation requires both discovering model failures and aligning discovery with practitioners' \textit{validation intents}.

Prior work has developed automated slice-finding methods to reduce the cost of searching large candidate spaces.
Representation-based methods, such as The Spotlight~\cite{deon2022spotlight} and Domino~\cite{eyuboglu2022domino}, locate error-prone regions in learned representation spaces but often require additional interpretation~\cite{hua2023deim}, whereas attribute-based methods, such as Slice Finder~\cite{chung2019slicefinder} and SliceLine~\cite{sagadeeva2021sliceline}, search metadata conditions and provide more interpretable slice descriptions.
Across representations, these methods primarily prioritize slices using model- and data-derived signals such as performance, size, or semantic coherence, which cannot fully capture their relevance to a practitioner's current validation task.

Interactive systems incorporate users' domain knowledge at different stages of slice finding.
Errudite~\cite{wu2019errudite} and Zeno~\cite{cabrera2023zeno}, for example, allow users to specify slice conditions or behavioral hypotheses before discovery, aligning the search with user-defined goals but requiring practitioners to operationalize high-level concerns into concrete attributes, queries, or slicing criteria~\cite{cabrera2023zeno,sivaraman2025tempo}.
In contrast, systems such as SliceTeller~\cite{zhang2023sliceteller} and AttributionScanner~\cite{xuan2025attributionscanner} automate candidate discovery and support subsequent visual inspection, reducing upfront specification while leaving users to judge task relevance after discovery.
This creates a key interaction dilemma: \textit{validation intent} must either be formalized early into concrete criteria or applied late through post-hoc filtering.
Moreover, once a relevant slice is identified, practitioners must still integrate evidence about the severity, scope, and context of the failure to assess whether it constitutes a meaningful model issue~\cite{xuan2025attributionscanner,yan2025vislix}.
These limitations motivate a workflow that can progressively ground high-level \textit{validation intent} in the data, use that grounding to steer slice discovery, and preserve it during diagnosis.

To address this gap, we present \tool, an intent-guided model validation system that supports a mixed-initiative workflow for progressively grounding high-level validation concerns before slice discovery.
Rather than treating natural-language input as a one-shot query, \tool uses it as a starting point for an inspectable and revisable grounding process.
The system connects a \textit{validation intent} to interpretable data attributes and representative instances, allowing users to examine how the system interprets their concern and refine that interpretation through feedback.
Building on this grounding, our \textit{Feature Graph} engine propagates relevance across related data attributes and incorporates user feedback to construct an evolving, intent-guided search space.
\tool then searches this space for problematic slices that are relevant to the current \textit{validation intent} and presents their definitions and associated metrics through a compact matrix graphical encoding.
For selected slices, the system coordinates diagnostic evidence across the \textit{Quality}, \textit{Coverage}, and \textit{Context} dimensions, helping users assess the severity, scope, and circumstances of the observed model behavior while recording their diagnostic judgments.
As a downstream aid, \tool synthesizes the selected slices, diagnostic evidence, and user judgments into concise insights and corresponding repair plans.

In a controlled study, 14 participants confirmed 125\% more slices spanning 80.7\% more distinct attributes with \tool{} than a Slice\-Teller based baseline in equal time (both Holm adjusted $p<.001$).
Three cases connected diagnosis to data changes and further training, yielding gains across three test slices per case in image recall (12.90--15.15 percentage points), speech unweighted average recall (7.24--7.89), and text precision (7.85--8.77), with precision or recall tradeoffs.
Interviews with three experts affirmed \tool{}'s practical value for connecting validation concerns with actionable repair plans.

In summary, our contributions are as follows:

\begin{enumerate}[noitemsep,leftmargin=*]
    \item We introduce an interaction approach for intent-guided slice finding that enables practitioners to progressively ground and refine high-level validation concerns before discovery, rather than requiring fully specified slicing criteria upfront or post-hoc relevance filtering after discovery.
    \item We instantiate this approach in \tool, an interactive model validation system that combines a user-refinable \textit{Feature Graph} for constructing an intent-guided search space with visual support for discovering and diagnosing relevant model failures.
    \item We provide empirical evidence from a controlled user study and expert interviews showing that intent-guided slice finding can improve the effectiveness and efficiency of model validation and help practitioners connect slice-level evidence to actionable repair decisions.
\end{enumerate}

\section{Related Work}
\label{sec:related-work}
\subsection{Slice-Based Model Validation}

Model Cards~\cite{mitchell2019modelcards} recommend evaluating models across demographic, phenotypic, and intersectional groups relevant to their intended use.
Oakden-Rayner et al.~\cite{oakdenrayner2020hiddenstratification} show that unrecognized subgroups can exhibit substantial degradation despite high aggregate performance, motivating validation at the subgroup level.

Slice Finder~\cite{chung2019slicefinder} identifies interpretable subgroups with significantly worse performance than the remaining data.
Robustness Gym~\cite{goel2021robustnessgym} and Zeno~\cite{cabrera2023zeno} support constructing, comparing, and reporting user-defined slices, while Zhang et al.~\cite{zhang2023sliceteller} integrate discovery with model comparison and effect estimation.
Once critical slices are specified, slice-based learning, group distributionally robust optimization, and selective data acquisition can improve their performance or training representation~\cite{chen2019slicebased,sagawa2020groupdro,tae2021slicetuner}, connecting local failures to development decisions.

Reporting and robust optimization methods typically assume known groups; interactive frameworks require users to define slicing functions, queries, or behavioral hypotheses.
Barash et al.~\cite{barash2019requirements} map business requirements to feature combinations and slices, making application context explicit but requiring a predefined combinatorial representation.
Translating broader deployment needs into a focused, revisable validation scope remains underexplored.
\tool grounds natural language deployment intents in interpretable attributes before discovery.

\subsection{Automated Data Slice Discovery}
Automated slice discovery searches for systematic failures using explicit attribute conditions or learned representations.

One group of methods searches for interpretable conditions over explicit data attributes.
Slice Finder~\cite{chung2019slicefinder} combines decision-tree induction with lattice search; SliceLine~\cite{sagadeeva2021sliceline} uses linear algebra and pruning for efficient lattice enumeration.
Pattern mining methods include DivExplorer~\cite{pastor2021divexplorer}, which identifies frequent itemsets with divergent behavior, and Premise~\cite{hedderich2022premise}, which applies Minimum Description Length to extract concise, nonredundant error patterns.
Their explicit feature-value predicates are directly inspectable, but search objectives typically emphasize performance, slice size, and conciseness rather than users' \textit{validation intents}.
\tool retains explicit feature-value predicates but uses user intent and feedback to focus and revise the attributes considered during discovery.

A second group uses learned representations when subgroup annotations are unavailable.
GEORGE~\cite{sohoni2020george} clusters model representations to estimate latent subclasses, whereas Spotlight~\cite{deon2022spotlight} optimizes for compact regions with concentrated model loss.
Mixture modeling approaches emphasize failures through different signals: Domino~\cite{eyuboglu2022domino} jointly models cross-modal embeddings, labels, and predictions; Edisa~\cite{hua2023deim} adapts this formulation to NLP using prediction-error distances and confidence; FACTS~\cite{yenamandra2023facts} clusters features trained to amplify spurious correlations.
Jain et al.~\cite{jain2023failuredirections} learn directions separating correct and incorrect predictions, while InfEmbed~\cite{wang2023infembed} groups errors with similar training data influences through influence embeddings.
DrML~\cite{zhang2023drml} probes vision classifiers with text in a shared vision-language space to identify influential attributes.
These methods reduce dependence on predefined metadata and expose unanticipated failures, but their groups inherit representation semantics and often require post hoc interpretation, which can limit transparency and transfer across models or validation settings.
\tool searches interpretable attributes so users can inspect and reuse the same slice conditions across models.

Neither representation alone ensures deployment relevance and actionable definitions~\cite{barash2019requirements,cabrera2023zeno}, motivating interactive approaches that bring domain knowledge into slice construction, selection, and analysis.

\subsection{Interactive Model Analysis with Data Slices}

FairVis~\cite{cabrera2019fairvis} combines user-specified groups with automatically suggested subgroups to support intersectional fairness audits.
Wu et al.~\cite{wu2019errudite} provide a domain-specific language for data groups and rewrite rules, making error hypotheses reproducible and testable.
Zeno~\cite{cabrera2023zeno} supports slices and test suites for behavioral evaluation across tasks and data types.
These systems incorporate users' hypotheses but require them to first translate application concerns into attributes, executable queries, or slicing functions.

More recent systems reduce this specification burden through natural-language input and mixed-initiative refinement.
AdaVision~\cite{gao2023adavision} retrieves and iteratively refines test examples from a natural language description of a visual group.
Slyman et al.~\cite{slyman2023vlslice} let users specify a subject and bias dimension, explore representation clusters, and refine vision-language slices.
VISLIX~\cite{yan2025vislix} combines automatic discovery, natural language explanations, and hypothesis testing for object detection.
Sivaraman et al.~\cite{sivaraman2025tempo} help data scientists and domain experts collaboratively define predictive tasks, cohorts, and metrics.
These approaches lower programming and data collection barriers but generally start from a relatively concrete group, bias dimension, failure hypothesis, or task specification.

Other systems emphasize the interpretation and refinement of automatically discovered slices.
Zhang et al.~\cite{zhang2023sliceteller} align slice definitions and metrics in a matrix for model comparison and what-if effect estimation.
AttributionScanner~\cite{xuan2025attributionscanner} combines attribution-weighted discovery, visual summaries, user annotations, and image classifier error mitigation.
ConceptSlicer~\cite{zhang2024conceptslicer} defines slices through visual concepts, describes failures, and supports data augmentation for model refinement.
Yan et al.~\cite{yan2025vislix} let users edit explanations and test hypotheses through visual and textual queries.
Although these systems support individual slice interpretation, users still assess application relevance and consolidate evidence across slices into an overall diagnosis.

Support remains divided between specifying slices before discovery and assessing relevance and synthesizing evidence afterward.
\tool carries domain priorities across these stages by grounding application intents before discovery, revising the feature space through feedback, and organizing selected slices and diagnostic evidence into insights and repair plans, with later evidence informing further scope refinement.

\section{Motivating Scenario and Design Goals}
\label{sec:motivation-design-goals}

\begin{figure*}[tbp]
  \centering
  \includegraphics[width=\textwidth]{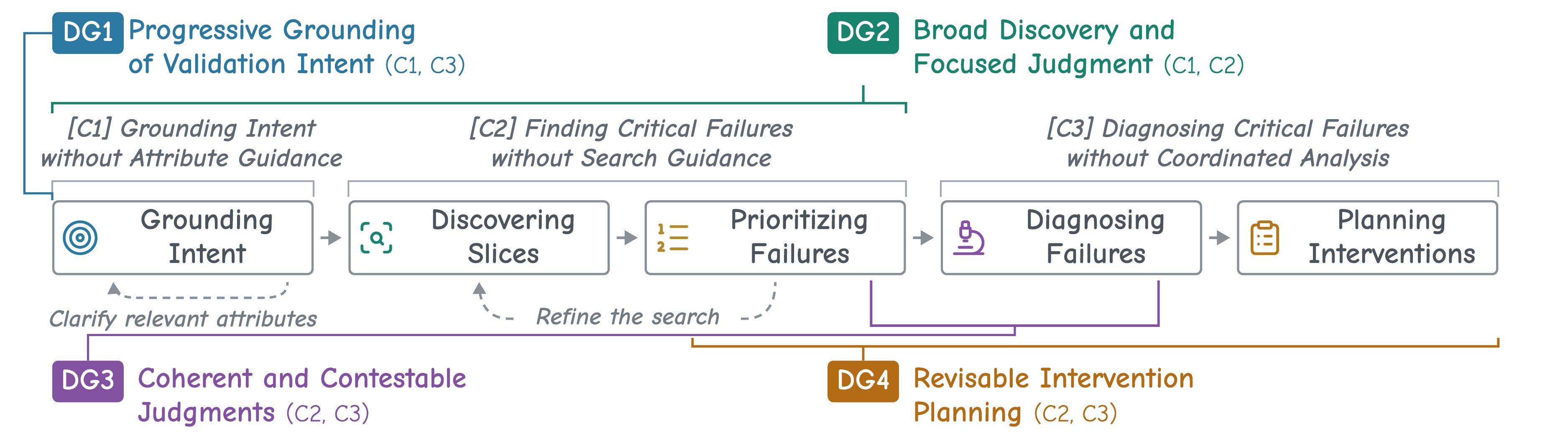}
  \caption{Practitioners' model validation process with three challenges (C1--C3) and four design goals (DG1--DG4).
  The process follows practitioners as they ground deployment concerns in data attributes, discover and prioritize problematic slices, investigate possible explanations, and plan interventions.
  Drawing on sensemaking and mixed-initiative interaction~\cite{russell1993sensemaking,horvitz1999mixedinitiative}, DG1 and DG2 support progressive clarification of relevant attributes and coordination between broad discovery and focused judgment.
  DG3 and DG4 build on research on external representations and explanatory debugging~\cite{zhang1994distributed,kulesza2015explanatory} to connect inspectable evidence with validation judgments and revisable intervention plans.
  Colored connectors associate goals with activities, while parenthetical references indicate the challenges each goal addresses.
  Dashed arrows highlight iteration within intent grounding and between slice discovery and prioritization.}
  \Description{Five activities proceed from grounding intent to discovering slices, prioritizing failures, diagnosing failures, and planning interventions.
  Three challenges concern grounding intent without attribute guidance, finding critical failures without search guidance, and diagnosing critical failures without coordinated analysis.
  Four design goals support progressive grounding, coordination of broad discovery with focused judgment, coherent and contestable judgments, and revisable intervention planning.
  The challenge references associate DG1 with C1 and C3, DG2 with C1 and C2, and both DG3 and DG4 with C2 and C3.
  A local loop at grounding indicates clarification of relevant attributes.
  A second loop returns from prioritizing failures to discovering slices to refine the search.}
  \label{fig:validation-design-goals}
\end{figure*}

An illustrative deployment scenario exposes three model validation \textbf{[C]}hallenges, informed by work on model evaluation and slice-based analysis~\cite{cabrera2023zeno,zhang2023sliceteller,sivaraman2025tempo}.
We derive four \textbf{[Design G]}oals from these challenges; \autoref{fig:validation-design-goals} relates them to the scenario's validation activities.

\subsection{Motivating Scenario}
\label{sec:motivating-scenario}
Amelia, an ML engineer for an online passport photo service, investigates whether its eyeglass detector systematically rejects valid photos under particular facial conditions.
Customer complaints suggest hair covering the eyes or dark eye contours, but do not specify how to locate these conditions in the validation data.

\noindent\textbf{\textit{[C1] Grounding Intent without Attribute Guidance.}}
Amelia considers \textit{bangs}, \textit{heavy makeup}, \textit{narrow eyes}, and \textit{bushy eyebrows} as possible interpretations of the complaints.
Yet \textit{bangs} does not indicate whether hair occludes the eyes, and dark contours may arise from makeup, eyebrows, shadows, or their combination.
Establishing evaluable conditions requires repeatedly selecting candidate attributes, inspecting associated images, and revising the validation scope.

\noindent\textbf{\textit{[C2] Finding Critical Failures without Search Guidance.}}
She must then determine which attribute combinations expose failures worth diagnosing.
Some slices match the complaints but contain few cases; others perform worse outside the reported context, while different conditions may describe nearly the same images.
Shortlisting failures requires comparing conditions, performance, and support, repeatedly moving between the candidate set and individual slices as new combinations emerge.

\noindent\textbf{\textit{[C3] Diagnosing Critical Failures without Coordinated Analysis.}}
A critical slice's poor performance may reflect ambiguous labels, insufficient training examples, or correlations between eyeglasses and other facial attributes.
Amelia inspects images, compares training and validation representation, and examines related slices to assess these explanations.
She must then decide whether to review labels, replace unreliable examples, or collect data for underrepresented conditions.
Without coordinated analysis, she conducts these checks separately and manually connects each finding to a candidate intervention.

\subsection{Design Goals}
\label{sec:design-goals}

C1--C3 reveal recurring needs to refine deployment concerns, compare failures, and connect evidence to interventions.
The goals draw on this scenario and work on sensemaking and human-AI interaction.

\paragraph[DG1: Enable Progressive Grounding of Validation Intent]{\textbf{\textup{[DG1]} \textit{Enable Progressive Grounding of Validation Intent.}}}
\label{sec:dg-progressive-scope}

Available attributes only partially describe Amelia's concern.
Russell et al.~\cite{russell1993sensemaking} describe how analysts revise representations when evidence does not fit their categories.
This perspective motivates treating \textit{validation intent} as an evolving interpretation.
Practitioners should be able to investigate plausible attribute interpretations through instance inspection and slice discovery, and reconsider which conditions represent their concern when failures or diagnostic evidence challenge that interpretation (C1, C3).

\paragraph[DG2: Coordinate Broad Discovery with Focused Judgment]{\textbf{\textup{[DG2]} \textit{Coordinate Broad Discovery with Focused Judgment.}}}
\label{sec:dg-focused-exploration}

Horvitz's principles of mixed-initiative interaction~\cite{horvitz1999mixedinitiative} combine automated assistance with opportunities for users to redirect analysis.
Computation can explore numerous combinations, while judging a severe but contextually distant failure requires Amelia's deployment knowledge.
Practitioners should be able to compare candidate slices, investigate selected failures, and redirect broader exploration as their priorities change.
Inspection judgments should guide subsequent discovery without requiring users to enumerate the corresponding attribute combinations (C1, C2).

\paragraph[DG3: Support Coherent and Contestable Validation Judgments]{\textbf{\textup{[DG3]} \textit{Support Coherent and Contestable Validation Judgments.}}}
\label{sec:dg-evidence-diagnosis}

Amelia must distinguish a severe failure supported by many cases from one based on a few ambiguous examples.
Zhang and Norman~\cite{zhang1994distributed} show how external representations make task information perceptible and structure reasoning.
We therefore aim to keep relationships among conditions, performance, support, and examples inspectable across prioritization and diagnosis.
Practitioners should be able to question either judgment using supporting and conflicting evidence without reconstructing these relationships across separate analyses (C2, C3).

\paragraph[DG4: Connect Diagnostic Evidence to Revisable Intervention Planning]{\textbf{\textup{[DG4]} \textit{Connect Diagnostic Evidence to Revisable Intervention Planning.}}}
\label{sec:dg-evidence-action}

Reviewing labels and collecting examples address different suspected problems within the same underperforming slice.
Kulesza et al.~\cite{kulesza2015explanatory} couple explanations with opportunities for correction and reversible feedback.
Extending this principle to intervention planning, each candidate action should remain connected to its suspected issue and supporting observations.
Practitioners should be able to revise the action and its priority as their assessment changes (C2, C3), preparing a training iteration whose expected benefits remain to be tested.

\section{Framework Overview}
\label{sec:framework}

\label{sec:framework-overview}

\begin{figure*}[tbp]
  \centering
  \includegraphics[width=\textwidth]{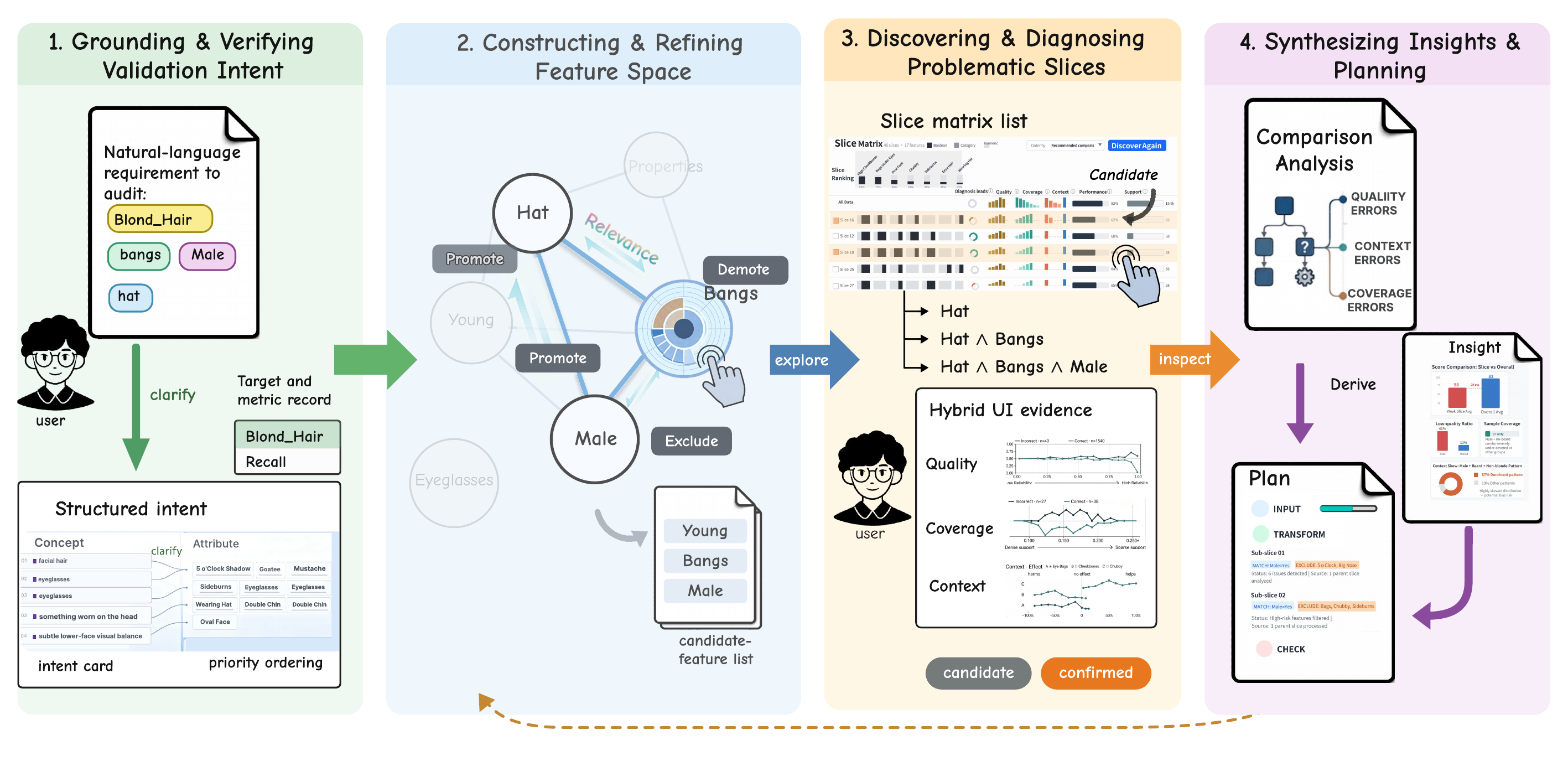}
  \caption{Overview of the \tool{} model validation framework:
  (1) ground and verify \textit{validation intent} through attribute mappings and representative examples;
  (2) refine candidate features using statistical relationships and user feedback;
  (3) discover problematic slices and inspect \textit{Quality}, \textit{Coverage}, and \textit{Context} evidence; and
  (4) synthesize accepted diagnoses into repair plans and assess performance changes.
  The dashed return arrow connects repair assessment to another round of feature refinement and slice discovery.}
  \Description{Four colored panels form a workflow from left to right.
  In panel 1, a user clarifies a natural language requirement into a structured intent card linking concepts to attributes and recording their priorities, alongside a blond hair prediction target and recall metric.
  Panel 2 shows a Feature Graph with Promote, Demote, and Exclude actions, a candidate feature list, and a feedback, reweight, and rediscover cycle.
  Panel 3 shows a Slice Matrix and progressively combined conditions, including hat, hat with bangs, and hat with bangs and male.
  Quality, Coverage, and Context charts support inspection, with badges distinguishing candidate and confirmed slices.
  Panel 4 connects a finding document, a plan document, and before-and-after metrics.
  A dashed arrow from the plan returns to feature refinement in panel 2.}
  \label{fig:system-architecture}
\end{figure*}

Guided by the design goals, we develop a framework that connects deployment intent with slice discovery, diagnosis, and intervention planning (\autoref{fig:system-architecture}).
Given validation data, model predictions, and interpretable attributes, \tool grounds the user's concern in candidate attributes, refines their relevance through the \textit{Feature Graph}, discovers and diagnoses slices, and synthesizes evidence into repair plans.
Intent clarification and feature feedback jointly support revision of the search scope (DG1, DG2), while slice inspection and evidence synthesis connect validation judgments to intervention decisions (DG3, DG4).
Repair outcomes can inform another round of feature refinement and slice discovery.

\subsection{Grounding and Verifying Validation Intent}
\label{sec:framework-intent}

\begin{figure*}[tbp]
  \centering
  \includegraphics[width=\textwidth]{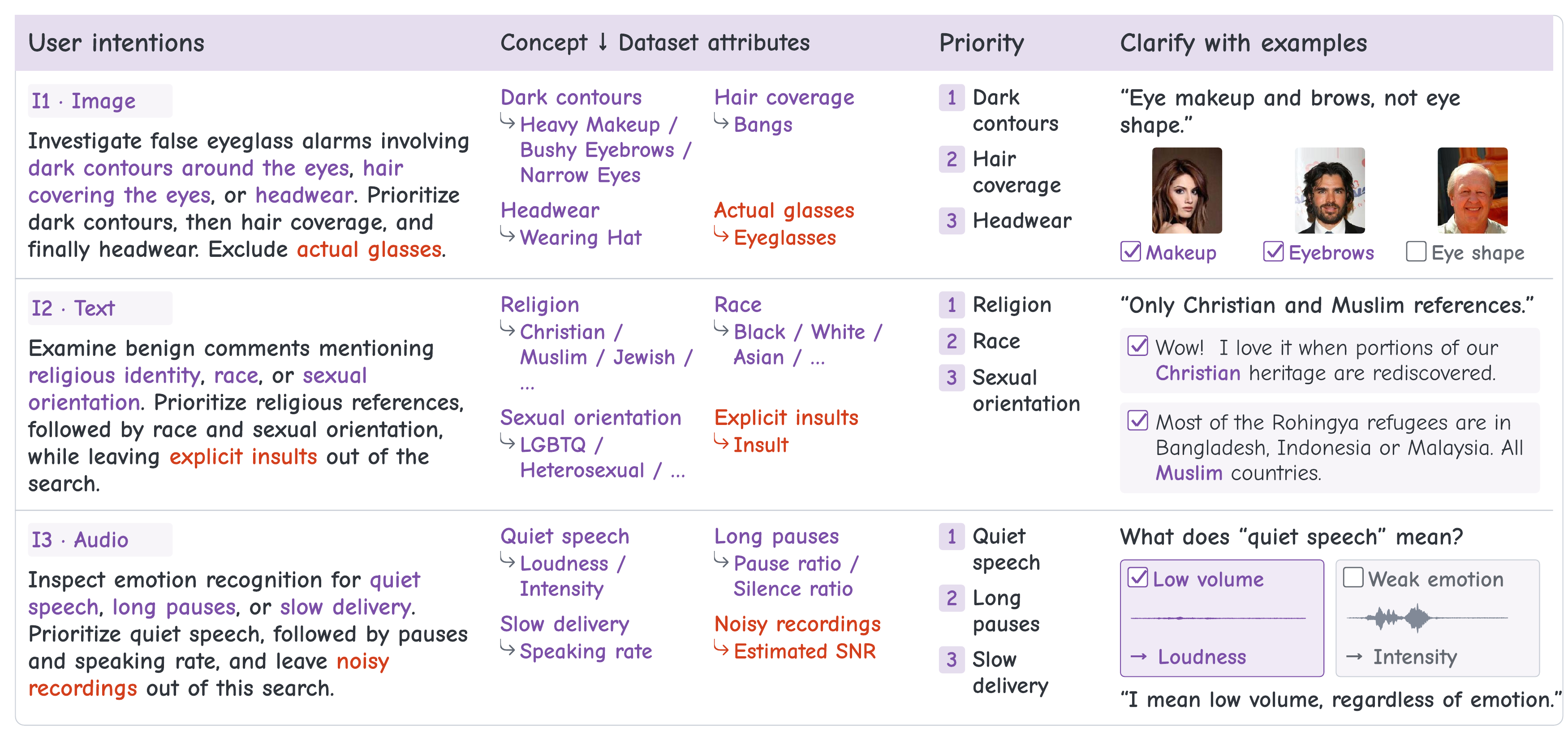}
  \caption{Grounding \textit{validation intent} across image, text, and audio examples.
  Each row maps a request (left) to attributes, priorities, and clarification examples (right).
  \protect\textcolor[HTML]{7C50A8}{\protect\rule{0.65em}{0.65em}}~Purple marks included concepts and \protect\textcolor[HTML]{D33F1D}{\protect\rule{0.65em}{0.65em}}~red marks exclusions; checked options show retained interpretations.
  Clarification resolves eye contours as makeup and eyebrows, religious references as Christian and Muslim mentions, and quiet speech as low volume rather than low annotated emotional intensity.
  Requests and choices are illustrative; samples come from CelebA~\cite{liu2015faceattributes}, Civil Comments~\cite{borkan2019nuanced}, and CREMA-D~\cite{cao2014cremad}, respectively.}
  \Description{A table has rows for image, text, and audio data and columns for natural language requests, concept-to-attribute mappings, priority, and clarification.
  Each request contains three included concepts and one exclusion.
  In the image row, dark contours map to heavy makeup, bushy eyebrows, and narrow eyes.
  Three photographs illustrate these candidates, with makeup and eyebrows selected and narrow eyes unselected.
  In the text row, religious references map to identity mention attributes.
  Two complete comments mention Christian heritage and Muslim countries, and both are selected.
  In the audio row, quiet speech maps to loudness or intensity.
  Two waveform cards contrast low volume with weak emotion: the low-volume recording is selected and the weak-emotion interpretation is not.
  The user's clarification reads, I mean low volume, regardless of emotion.
  Priority lists rank the included concepts separately for each modality.}
  \label{fig:intent-grounding}
\end{figure*}

\tool represents a deployment concern through candidate attribute mappings and retrieves examples for their verification (\autoref{fig:intent-grounding}).

We represent \textit{validation intent} as a target metric and a collection of concepts, each linked to candidate data attributes, an inclusion or exclusion preference, and a priority where applicable.
This representation applies to image, text, and audio concerns through their respective attribute catalogs.
An LLM drafts this representation from the user's requirement and the available attribute descriptions, retaining the original phrase for each concept.
One concept can remain associated with several plausible attributes until the user reviews the mapping.
The evaluation metric is revisable while the model's prediction target remains fixed (DG1).

Example retrieval combines attribute constraints with semantic ranking: labels define eligible instances, while an encoder ranks them against a query combining the user's concept and the candidate attribute description (DG1, DG3).
For images, we use CLIP~\cite{radford2021clip} to rank instances by cosine similarity between image and query embeddings.
The same procedure can be extended to text using Sentence-BERT~\cite{reimers2019sentencebert} and to audio using CLAP~\cite{wu2022clap}, with each encoder representing queries and instances in a shared semantic space.
In the image implementation, retrieval favors examples without competing candidate attributes, supplementing them with explicitly marked overlapping cases when needed.
The confirmed mappings and priorities initialize the feature space for subsequent slice discovery.

\subsection{Constructing and Refining the Feature Space}
\label{sec:framework-feature-space}

\begin{figure}[tbp]
  \centering
  \includegraphics[width=\columnwidth]{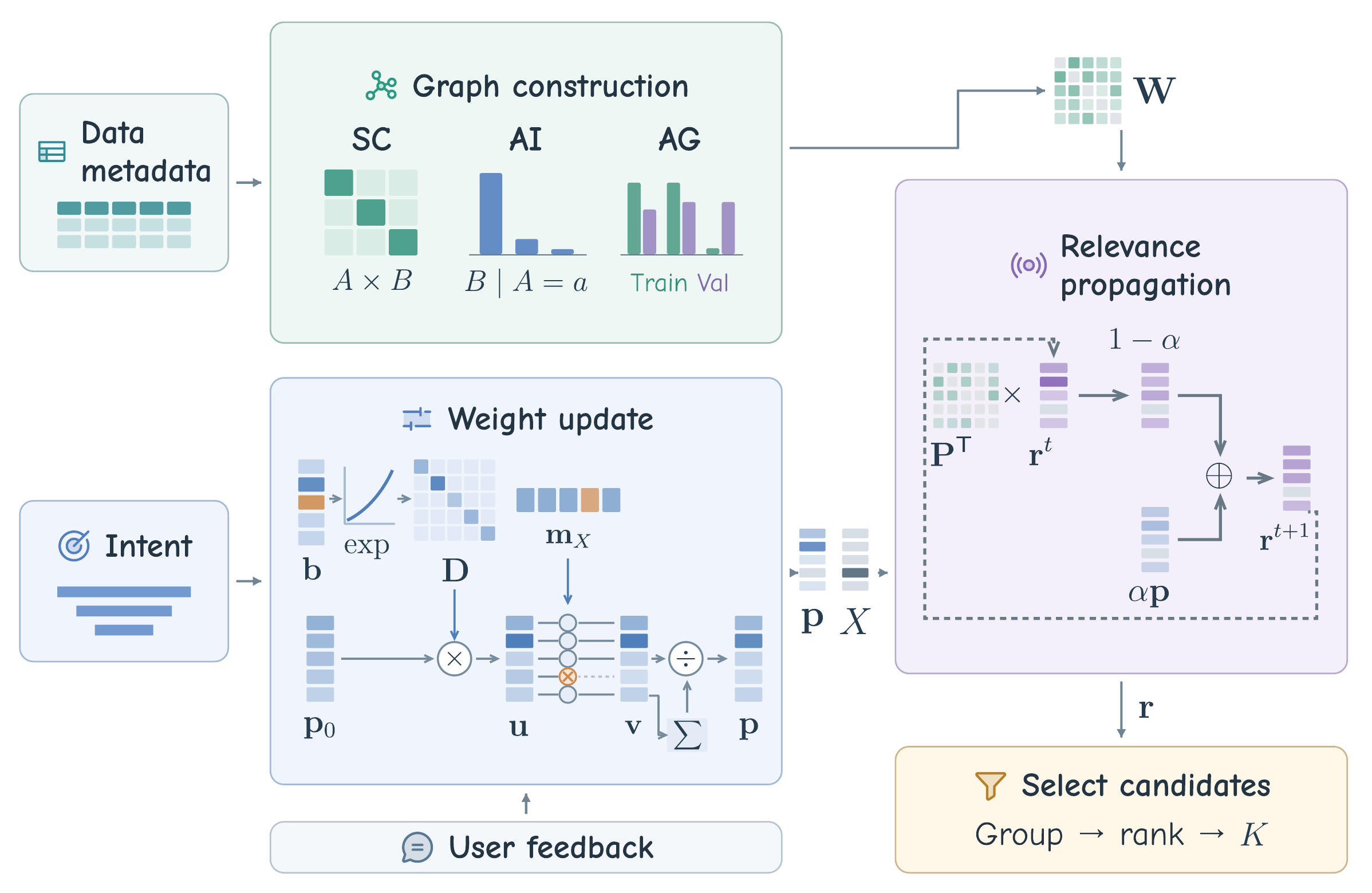}
  \caption{Intent-guided feature space refinement.
  Attribute relationships and user feedback jointly determine candidate relevance for slice discovery.
  Selection prioritizes intent seeds, then endorsed attributes, and finally graph expansion candidates.
  Teal denotes graph relationships, blue preference weights, purple propagated relevance, and orange negative feedback or exclusions.
  Cell intensity indicates magnitude; the dashed loop represents iterative relevance updates.}
  \Description{Two input branches converge on relevance propagation.
  Data metadata feeds graph construction, where a heatmap and two bar charts represent association, conditional imbalance, and training versus validation distributions.
  Their combination produces a relationship matrix W.
  Intent and user feedback feed weight update: a bias vector passes through an exponential transform to a diagonal matrix, which multiplies the initial preference vector.
  A separate exclusion mask controls parallel channel gates before the resulting vector is divided by its sum.
  The normalized preferences and excluded set join W at the propagation module, which combines a matrix-vector neighbor contribution with a preference contribution and repeats the update through a dashed loop.
  The resulting relevance vector feeds grouped candidate ranking and selection.}
  \label{fig:feature-graph-process}
\end{figure}

Confirmed attribute mappings and priorities initialize the \textit{Feature Graph} that combines statistical relationships with user feedback to guide slice discovery (\autoref{fig:feature-graph-process}).

\subsubsection{Constructing the Feature Graph.}
The undirected graph represents interpretable attributes as nodes, with node weights encoding intent and edge weights capturing statistical relationships.
Binary and categorical values are retained; numeric values are discretized into bins.

\paragraph{Initializing Node Weights.}
For nodes $V$, the seed distribution $s_v$ assigns 35\% of its weight to the prediction target and distributes the remainder among confirmed attributes by user priority.
The target anchors task relevance but is excluded from slice conditions.
We retain a uniform reserve for exploring unmentioned attributes:
\begin{equation}
  p_v^{(0)}=\mu\cdot s_v+\frac{1-\mu}{|V|}, \qquad v\in V.
  \label{eq:node-initial-preference}
\end{equation}
We set $\mu=0.75$, retaining 75\% for intent preferences and 25\% for exploration; \autoref{appendix:feature-graph} defines the priority weights and seed distribution.

\paragraph{Computing Edge Weights.}
We adapt Yang et al.'s~\cite{yang2023change} characterization of subpopulation shift into three pairwise signals.
\textit{Spurious Correlations (SC)} uses normalized mutual information between training attributes to flag dependencies for investigating potential spurious reliance.
\textit{Attribute Imbalance (AI)} combines conditional training entropy deficit and probability range to identify underrepresented combinations.
\textit{Attribute Generalization (AG)} weights conditional validation frequencies by training rarity to identify combinations with little or no training support, including under balanced training proportions.
Taking the larger directional scores for \textit{AI} and \textit{AG}, we combine the signals as:
\begin{equation}
  w_{A,B}=F_{A,B}\bigl[1-(1-\lambda\mathrm{SC}_{A,B})(1-\gamma\mathrm{AI}_{A,B})(1-\theta\mathrm{AG}_{A,B})\bigr].
  \label{eq:feature-edge-weight}
\end{equation}
The validation support factor $F_{A,B}$ discounts rare combinations, while the bounded combination preserves strong individual signals instead of averaging them down.
Support filtering and a cap of 20 edges per node restrict propagation through weakly supported or highly connected attributes; \autoref{appendix:feature-graph} lists weighting and activation parameters.

\subsubsection{Incorporating Interactive Feedback.}
Users redirect discovery by revising attribute preferences and search eligibility in the graph (DG1, DG2).
We encode \textit{Star}, \textit{Promote}, \textit{Pin}, and \textit{Demote} as biases $b_v=d_s$, $d_p$, $b_{\max}$, and $-d_p$, respectively, with $0<d_s<d_p<b_{\max}$ and zero for unmodified nodes.
\textit{Exclude} places nodes in $X$; the fixed prediction target is not editable.
We remove excluded seeds, recompute \autoref{eq:node-initial-preference}, and apply the biases:
\begin{equation}
  p_v=\frac{\mathbf{1}[v\notin X]\cdot p_v^{(0)}\cdot\exp(\beta\cdot b_v)}{\sum_{u\in V\setminus X}p_u^{(0)}\cdot\exp(\beta\cdot b_u)}, \qquad v\in V.
  \label{eq:node-feedback-preference}
\end{equation}
Here, we use $d_s=0.5$, $d_p=1$, $b_{\max}=5$, and $\beta=1$.

Demotion retains positive preference, whereas exclusion removes propagation paths and candidate eligibility.
\textit{Pin} gives the strongest preference without requiring the attribute in every slice.

\subsubsection{Propagating Attribute Relevance.}
Personalized PageRank~\cite{haveliwala2002topicsensitive} propagates the revised preferences through attribute relationships to extend discovery beyond explicit selections:
\begin{equation}
  \mathbf{r}^{t+1}=\alpha\cdot\mathbf{p}+(1-\alpha)\cdot P^{\mathsf T}\cdot\mathbf{r}^{t}.
  \label{eq:feature-relevance-propagation}
\end{equation}
Here, $\mathbf{p}$ contains the revised preferences and $P$ the normalized transition weights over active edges.
We set $\alpha=0.25$ to retain 25\% user preference alongside 75\% graph propagation.
Starting from $\mathbf{r}^{0}=\mathbf{p}$, iteration stops at $\|\mathbf{r}^{t+1}-\mathbf{r}^{t}\|_{\infty}<10^{-8}$ or 100 iterations.
Discovery uses at most $K=20$ attributes: grounded seeds first, then other attributes with positive feedback, followed by graph expansion candidates, ordered by relevance within each group (DG2).

\subsubsection{Updating Edge Weights.}
Discovered failures provide feedback for refining graph relationships.
The largest contributing slice severity strengthens active edges within a slice and between its attributes and intent seeds; candidates absent from returned slices contribute a fixed negative signal to their active seed connections.
We apply this signal in logit space:
\begin{equation}
  w'_{A,B}=\sigma\!\left(\operatorname{clip}\!\left(\ln\frac{w_{A,B}}{1-w_{A,B}}+\eta\cdot s_{A,B},-L,L\right)\right),
  \label{eq:feature-discovery-update}
\end{equation}
where $s_{A,B}$ is the discovery signal, $\eta$ its update rate, $\operatorname{clip}$ bounds the logit to $[-L,L]$, and $\sigma$ is the logistic function.
Setting $L=4.595$ keeps weights approximately within $[0.01,0.99]$ to permit subsequent adjustment.
Negative updates use a smaller rate because absence from returned slices may reflect search limits rather than irrelevance; explicit priorities and exclusions remain unchanged.

\subsection{Discovering and Diagnosing Slices}
\label{sec:framework-slices}

The refined \textit{Feature Graph} provides candidate attributes that delimit slice discovery and relevance weights that guide prioritization of the resulting failures.
We then examine selected slices using data and model evidence, connecting observed performance gaps to possible explanations that inform intervention planning (DG3, DG4).

\subsubsection{Automated Slice Discovery}
\paragraph{Discovering Candidate Slices.}
We adapt the subgroup mining formulation of H-DivExplorer~\cite{pastor2023hierarchical} to the candidate attributes.
Our implementation enumerates frequent combinations of attribute conditions, pruning those below the minimum support before extending them with additional conditions.
Each combination defines a slice whose performance is compared with the overall validation population.
We retain slices meeting the performance gap and statistical screening thresholds, and remove more specific combinations whose gaps differ little from a retained, simpler slice.

\paragraph{Prioritizing Discovered Slices.}
Our ranking mechanism weights performance degradation by intent relevance and adjusts the score for sample support (DG2, DG3).
For each retained slice $S$, let $A_S$ be its condition attributes, $n_S$ its validation sample count, and $\Delta_S\geq0$ its performance degradation relative to the overall validation population under the selected metric.
Using the propagated attribute relevance $r_v$, we define
\begin{equation}
  R(S)=\rho\max_{v\in A_S}r_v
  +(1-\rho)\frac{1}{|A_S|}\sum_{v\in A_S}r_v.
  \label{eq:slice-intent-relevance}
\end{equation}
We set $\rho=0.6$ to give greater weight to the strongest intent connection while retaining the remaining conditions' relevance through the mean.
The priority score is
\begin{equation}
  \begin{aligned}
    P(S)={}&R(S)\cdot\min\!\left(\frac{\Delta_S}{\Delta_{\mathrm{ref}}},1\right)\\
    &\cdot\left[\kappa+(1-\kappa)\min\!\left(
      \frac{\log(1+n_S-n_{\min})}{\log(1+n_{\mathrm{ref}}-n_{\min})},1
    \right)\right],
  \end{aligned}
  \label{eq:slice-priority}
\end{equation}
where $n_{\min}$ is the discovery minimum support count.
Multiplication gives high priority to slices that combine intent relevance with substantial degradation.
We set $\Delta_{\mathrm{ref}}=0.20$, so gaps beyond 20 percentage points receive no further weight.
The support term increases logarithmically from $\kappa=0.5$ to one, giving additional samples diminishing influence while retaining half the score for slices at the minimum support.
We derive $n_{\mathrm{ref}}$ from three times the minimum support ratio, capped at 20\% of the validation population, rounding the count up and requiring at least $n_{\min}+1$ samples.
This reference ties support saturation to the discovery threshold; the bounded weight limits the preference for larger slices to a factor of two.
We rank slices by descending $P(S)$.
For equal priority scores, we prioritize higher intent relevance, followed by larger performance gaps, greater support, and fewer conditions.

\subsubsection{Multidimensional Slice Diagnosis}
Data centric AI research identifies data collection, validation, and refinement as complementary routes to improving model performance~\cite{zha2025datacentric,whang2023datacollection}.
Through literature synthesis and multiple rounds of internal team discussion, we organized these concerns into three diagnostic dimensions: \textit{Quality}, \textit{Coverage}, and \textit{Context}.
We use the MECE (Mutually Exclusive, Collectively Exhaustive) principle as an organizing criterion, seeking distinct diagnostic questions and coverage of the reviewed concerns~\cite{minto1996pyramid}.

Across image, text, and audio studies, label errors, incorrect translations, and invalid content share a concern with the reliability of individual inputs and annotations, which we consolidate under \semanticlabel{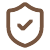}{Quality}~\cite{northcutt2021pervasive,kreutzer2022quality}.
Reliable samples can still provide insufficient or redundant training support: underrepresented attribute combinations, duplicated text, and limited speaker diversity show why representation extends beyond raw sample counts~\cite{yang2023change,lee2022deduplicating,ardila2020common}.
We therefore distinguish \semanticlabel{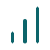}{Coverage}, which examines whether the selected conditions have sufficient and varied training data.

Shortcut learning and annotation artifacts reveal a separate concern: predictive cues can support benchmark success without capturing the intended task relationships~\cite{geirhos2020shortcut,gururangan2018annotation}.
Because sample validity and training support do not determine which relationships a model uses, we retain \semanticlabel{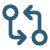}{Context} to examine associations among conditions, labels, and predictions.
These boundaries distinguish diagnostic questions; a slice may exhibit problems in more than one dimension.
The specific metrics used for each modality and task are detailed in 
\autoref{appendix:diagnostic-measures-appendix}.

\subsection{Synthesizing Insights and Repair Plans}
Slice measurements, examples, and user interpretations form the input to insight synthesis, which groups compatible diagnoses and translates accepted findings into training data interventions.

\subsubsection{Synthesizing Evidence into Insights}
Each diagnosis records slice conditions, measured observations, and user interpretation separately (DG3).
The system groups diagnoses by their diagnostic dimension, interpretation, and permitted repair action, determining which findings can inform a common intervention.
An LLM summarizes each group into a problem description and repair direction, retaining references to the contributing slices and evidence.
The grouped records define the scope for synthesis and preserve each diagnosis's evidence for review (DG3, DG4).

\subsubsection{Preparing Data Repairs from Insights}
Accepted insights define the target conditions, source evidence, and operation for each proposed adjustment (DG4).
For \textit{Quality}, the system replaces identified low quality training samples with higher quality samples matching the target conditions.
For \textit{Coverage}, it adds or substitutes samples to increase support and diversity for underrepresented conditions.
For \textit{Context}, it increases representation of uncommon condition combinations to test the relevance of a suspected association, without treating the diagnostic signal as proof of inappropriate reliance.
The resulting plan retains the data budget and performance constraints for preparing the revised training set and assessing targeted gains after retraining.

\section{System Interface and Implementation}
\label{sec:system-interface}

\begin{figure*}[tbp]
  \centering
  \includegraphics[width=\textwidth]{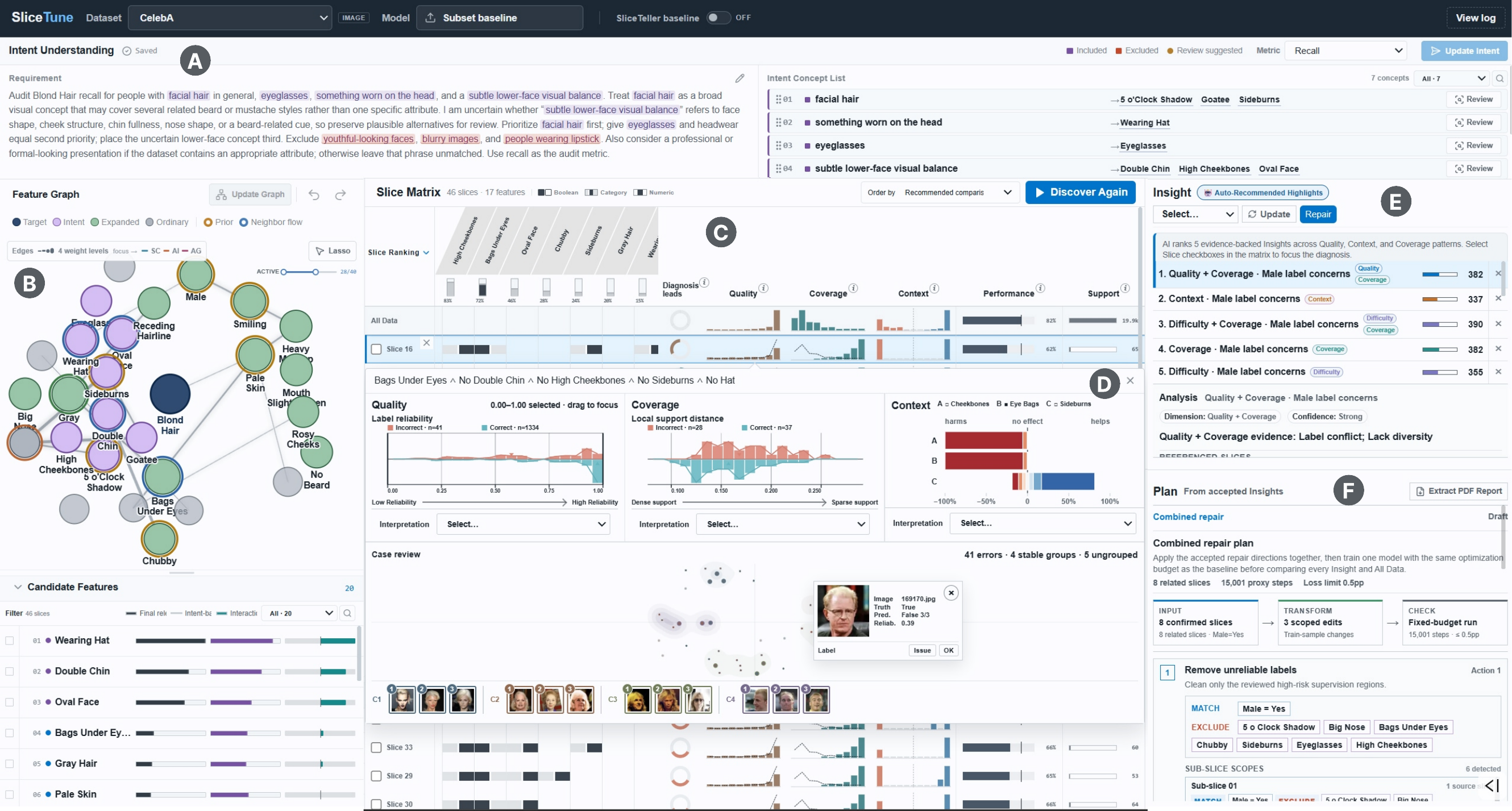}
  \caption{\tool's coordinated workspace for intent-guided model validation. The \semanticlabel{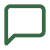}{Intent Bar} (A) anchors the validation requirement; the \semanticlabel{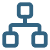}{Feature Graph} (B) and \semanticlabel{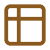}{Slice Matrix} (C) support feature and subgroup exploration; the \semanticlabel{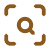}{Detail View} (D) organizes diagnostic evidence; and the \semanticlabel{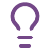}{Insight} (E) and \semanticlabel{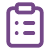}{Repair Plan} (F) panels preserve the connection from reviewed evidence to proposed intervention.}
  \Description{A system screenshot with six lettered regions. A spans the top, showing a natural language requirement, mapped concept list, and Recall as the selected metric. B occupies the left column, with an attribute graph above a ranked candidate feature list. C occupies the center, where slice rows align condition marks, Quality, Coverage, Context, performance, and support. D expands below a selected row and shows three diagnostic charts, interpretation selectors, clustered error examples, and an image inspection card. E is the upper right panel, listing synthesized insights and their evidence. F is the lower right panel, showing a combined repair plan with input slices, scoped training data edits, a fixed budget check, and the conditions for a proposed adjustment.}
  \label{fig:system-interface-overview}
\end{figure*}

\tool{} implements the framework as a coordinated workspace (\autoref{fig:system-interface-overview}) in which users refine a validation concern, compare slices, inspect evidence, and review proposed training data changes.
We describe how users navigate these views and carry their selections and judgments into repair planning.

\subsection{Intent and Feature Exploration}
\label{sec:interface-intent}

The \semanticlabel{intent}{Intent Bar} (\hyperref[fig:system-interface-overview]{\autoref*{fig:system-interface-overview}A}) allows users to describe a validation concern and review its mappings to candidate attributes.
Retrieved images help clarify mappings before confirmation: Amelia can compare \textit{heavy makeup} and \textit{bushy eyebrows} against the reported dark eye contours, retaining either or both interpretations.
Users can add attributes or revise priorities; confirmed choices initialize the \semanticlabel{graph}{Feature Graph} (\hyperref[fig:system-interface-overview]{\autoref*{fig:system-interface-overview}B}) for exploring related attributes.

\begin{figure*}[tbp]
  \centering
  \includegraphics[width=\linewidth]{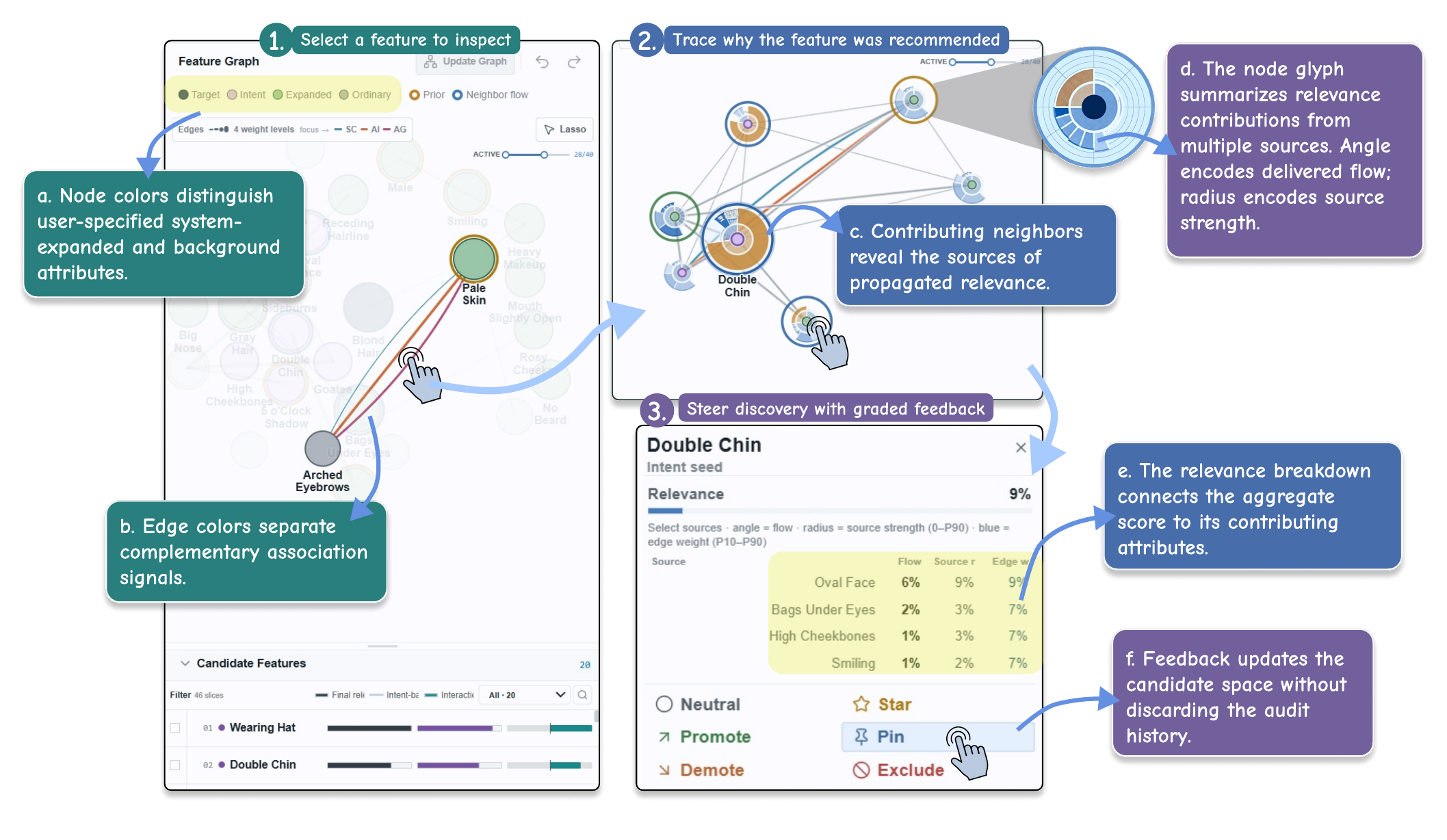}
  \caption{Exploring and refining the \textit{Feature Graph} (\hyperref[fig:system-interface-overview]{\autoref*{fig:system-interface-overview}B}): (a--b) inspect attribute roles and associations; (c--e) trace an attribute's relevance to its contributing neighbors; and (f) adjust its priority or eligibility for slice discovery. The \textit{Candidate Features} list summarizes the resulting search space.}
  \Description{A Feature Graph view. Nodes are attribute names colored by source: purple for intent attributes, green for expanded attributes, and gray for ordinary attributes; edge thickness encodes aggregated association. A selected node shows a Relevance Card that traces its score to neighboring contributors, with sector angle representing delivered flow, sector radius representing source strength, and edge value representing transition weight. A graded feedback menu offers Star, Promote, Pin, Demote, and Exclude, and a Candidate Features list appears below the graph.}
  \label{fig:feature-graph-view}
\end{figure*}

The \textit{Feature Graph} presents attributes together with their statistical relationships (\hyperref[fig:feature-graph-view]{\autoref*{fig:feature-graph-view}a--b}).
Node colors distinguish the prediction \textit{Target} in dark blue (\featuremark{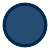}), attributes mapped from the user's \textit{Intent} in purple (\featuremark{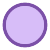}), \textit{Expanded} attributes in green (\featuremark{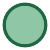}), and \textit{Ordinary} attributes in gray (\featuremark{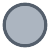}).
Users can distinguish attributes originating in their request from those introduced during exploration.
Edge width encodes association strength (\autoref{sec:framework-feature-space}), exposing the relationships used to recommend further attributes.

Before retaining a recommended attribute, users can inspect its contributing neighbors and relevance breakdown (\hyperref[fig:feature-graph-view]{\autoref*{fig:feature-graph-view}c--e}).
The node glyph represents contributions as sectors: sector angle encodes delivered relevance, while radius represents the contributing attribute's relevance.
The \textit{Relevance Card} lists these contributions alongside the intent seed and resulting relevance, distinguishing direct intent weight from propagated relevance.

Users adjust an attribute through the feedback menu (\hyperref[fig:feature-graph-view]{\autoref*{fig:feature-graph-view}f}).
\textit{Star} (\feedbackicon{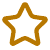}), \textit{Promote} (\feedbackicon{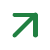}), and \textit{Pin} (\feedbackicon{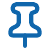}) apply progressively stronger positive preferences, while \textit{Demote} (\feedbackicon{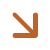}) reduces an attribute's influence and \textit{Exclude} (\feedbackicon{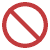}) removes it from propagation and the candidate set.
This distinguishes lower exploration priority from removal from scope.
Users review the resulting search space in the \textit{Candidate Features} list before discovery.

\subsection{Slice Exploration and Comparison}
\label{sec:interface-slices}

Users compare the discovered slices in the \semanticlabel{matrix}{Slice Matrix} (\hyperref[fig:system-interface-overview]{\autoref*{fig:system-interface-overview}C}), with one slice per row.
Attribute columns on the left encode its conditions, while columns on the right align diagnostic summaries, performance, and sample support.
Boolean conditions use two segments for true and false (\conditionmark{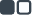}); categorical conditions use one segment per value (\conditionmark{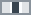}); and numeric conditions mark an interval within the attribute's range (\conditionmark{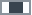}).
Dark marks indicate the selected values or intervals, allowing users to compare shared and differing conditions across rows without reading each slice as a separate rule.
Hovering over a condition reveals its attribute and value.

Compact distributions summarize \textit{Quality} and \textit{Coverage}, while diverging bars summarize \textit{Context} contrasts.
The \textit{All Data} row provides an overall reference; performance bars also include a reference tick so users can read each slice's gap alongside its score (Recall in \hyperref[fig:system-interface-overview]{\autoref*{fig:system-interface-overview}C}).
Reading across a row relates weak performance to diagnostic signals, while comparing down a column reveals differences among slices.
For slices with comparable performance gaps, the aligned support counts show whether the estimates rest on similar numbers of cases.
Users change the ranking through \textit{Order by} to prioritize slices for closer inspection.

Selecting an attribute in the \textit{Feature Graph} highlights its corresponding matrix column, and filters in the \textit{Candidate Features} list restrict the rows to slices containing all selected attributes.
Within the filtered rows, users can compare the remaining conditions to examine which combinations accompany changes in performance.
Clicking a slice opens the \semanticlabel{detail}{Detail View} beside the selected row (\hyperref[fig:system-interface-overview]{\autoref*{fig:system-interface-overview}D}), retaining its conditions and comparison context while users inspect distributions and individual examples.

\begin{figure*}[tbp]
  \centering
  \includegraphics[width=\textwidth]{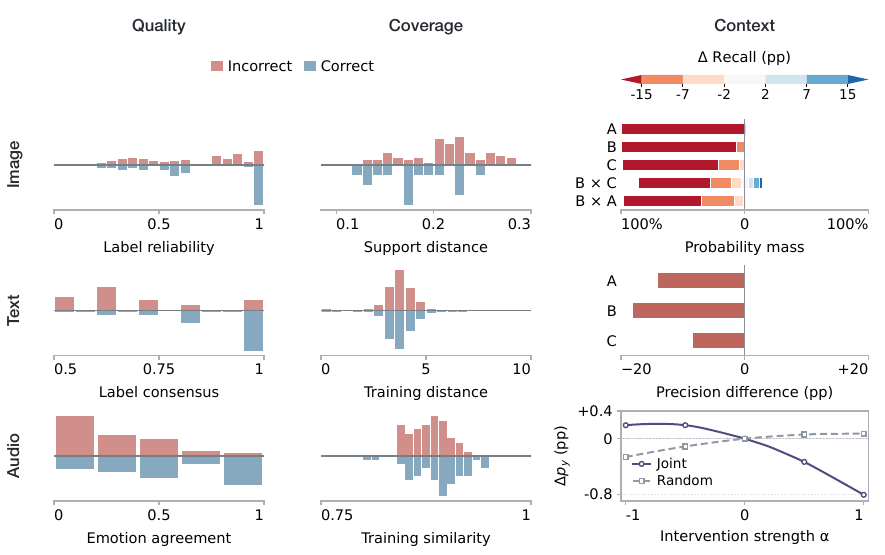}
  \caption{
  Validation slices from CelebA, CivilComments, and CREMA-D (rows).
  \textit{Quality}/\textit{Coverage} distributions are separately normalized for incorrect (red, above) and correct (blue, below) predictions.
  \textit{Context} shows approximate probability masses over Recall differences (image; paired rows show interaction contrasts), Precision contrasts between cohorts differing in one condition (text), and changes in mean true class probability $p_y$ from $\alpha=0$ under joint condition versus random directions (audio).
  A/B/C: Male = Yes, Attractive = No, No Beard = Yes (image); christian = True, has\_exclamation = False, has\_question = True (text).
  Image \textit{Coverage}/\textit{Context} uses Blond Hair positives; differences are in percentage points.}
  \Description{Nine plots arranged in rows for CelebA images, CivilComments text, and CREMA-D audio, and columns for Quality, Coverage, and Context.
  The first two columns use mirrored outcome distributions.
  Image Context uses diverging bars with a seven-bin color key above the panel.
  Text Context contains three negative Precision contrasts.
  Audio Context compares the probability response to joint condition directions with a random reference, using solid purple and dashed gray curves and sparse hollow markers.}
  \label{fig:slice-detail-grid}
\end{figure*}

\subsection{Evidence Inspection and Diagnosis}
\label{sec:interface-diagnosis}

The \textit{Detail View} (\hyperref[fig:system-interface-overview]{\autoref*{fig:system-interface-overview}D}) helps users identify data properties associated with a selected slice's errors and inspect examples to assess an explanation.

The \semanticlabel{quality}{Quality} and \semanticlabel{coverage}{Coverage} panels place distributions for incorrect and correct predictions above and below a shared axis.
Separate normalization allows shape comparison despite unequal group sizes.
Errors concentrated at low label reliability motivate annotation checks; similar distributions across outcomes provide less support for that explanation.
The \textit{Coverage} comparison similarly reveals whether errors concentrate among samples with sparse training support.
For \semanticlabel{context}{Context}, diverging bars show negative, near zero, and positive performance contrasts between condition cohorts defined by the slice's attributes.
\autoref{fig:slice-detail-grid} illustrates these comparisons across image, text, and audio data.

Users select a score range to inspect corresponding errors in \textit{Case Review}, where a content projection and representative thumbnails organize similar images.
Opening a sample shows its image, recorded label, prediction, and reliability score to help distinguish annotation problems from model errors on acceptable labels.
Comparing similar examples helps users assess whether a disputed label is isolated or recurring before recording a slice interpretation.
\textit{Issue} and \textit{OK} marks preserve these sample judgments alongside the statistical evidence.

The \textit{Interpretation} selector records a revisable slice explanation for each dimension, separately from sample marks: disputing one label does not diagnose the entire slice.
They can retain a concern in one dimension while recording no issue in another.
Interpretations and reviewed examples inform insight synthesis.

\begin{figure*}[tbp]
  \centering
  \includegraphics[width=\textwidth]{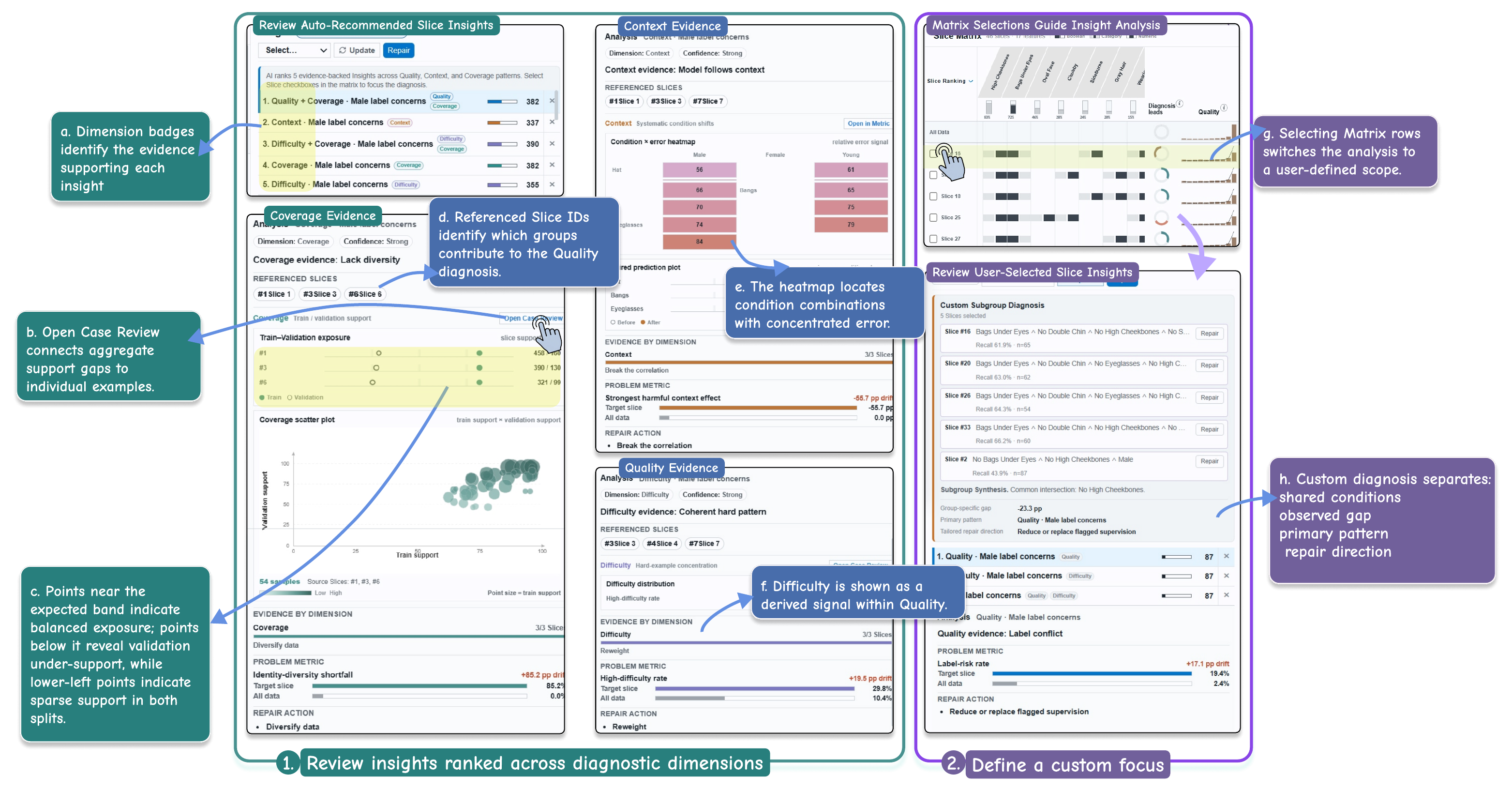}
  \caption{Reviewing synthesized insights in the \textit{Insight} panel (\hyperref[fig:system-interface-overview]{\autoref*{fig:system-interface-overview}E}). Left: automatically recommended insights expand into analysis cards with dimension badges, referenced slices, diagnostic evidence, and proposed repair directions. Right: selecting rows in the \textit{Slice Matrix} (\hyperref[fig:system-interface-overview]{\autoref*{fig:system-interface-overview}C}) defines a custom analysis scope.}
  \Description{An enlarged view of insight review with two workflows. The left side shows automatically recommended insights and expanded analysis cards containing referenced slice IDs, training and validation support comparisons, a condition by error heatmap, paired prediction plots, and difficulty evidence. The right side connects selected matrix rows to a custom subgroup diagnosis, listing shared conditions, the observed performance gap, diagnostic patterns, and proposed repair directions.}
  \label{fig:diagnostic-detail-view}
\end{figure*}

\subsection{Insight Review and Repair Planning}
\label{sec:interface-repair}

After diagnosing individual slices, users review the \semanticlabel{insight}{Insight} panel (\autoref{fig:diagnostic-detail-view}) to decide which findings warrant a common repair direction.
They can inspect recommended insights or select matrix rows for a custom scope, checking whether shared conditions and performance gaps support a common explanation.
Expanding an insight exposes its evidence and contributing slice IDs.
For example, the \textit{Coverage} analysis compares training and validation support so users can distinguish a relative support deficit from sparsity in both splits.
\textit{Open Case Review} provides the corresponding examples for checking the proposed direction.

\begin{figure*}[tbp]
  \centering
  \includegraphics[width=0.92\textwidth]{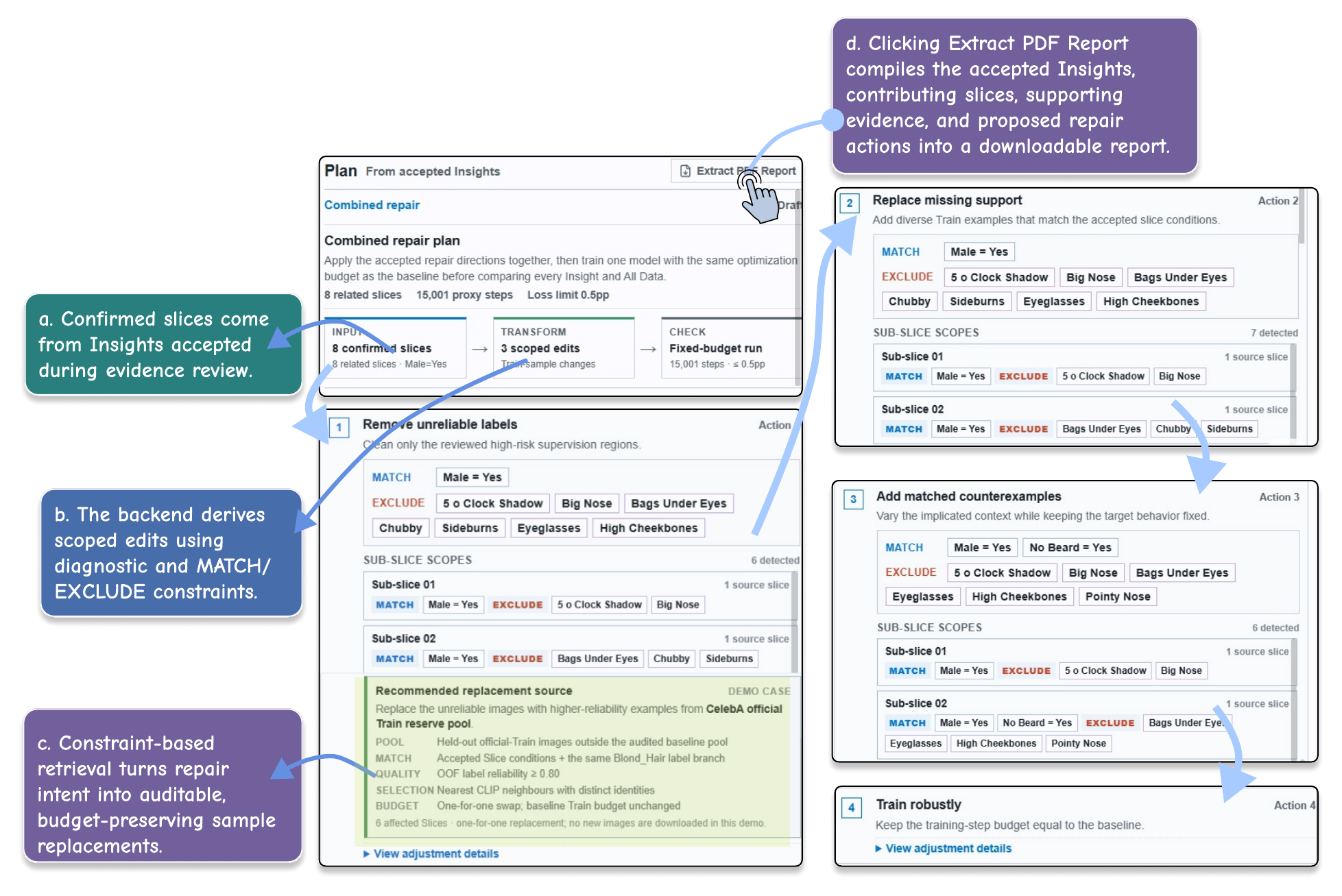}
  \caption{The \textit{Repair Plan} view (enlarged from \hyperref[fig:system-interface-overview]{\autoref*{fig:system-interface-overview}F}). A draft plan traces each accepted insight to its source slices and the repair rule it generates, combining three data-intervention cards---\textit{Remove unreliable labels}, \textit{Replace missing support}, \textit{Add matched counterexamples}---with an execution constraint (\textit{Train robustly}).}
  \Description{A repair plan view. A draft plan traces each accepted insight to its source slices and the repair rule it generates. Three data-intervention cards show the proposed operations: Remove unreliable labels for the Quality dimension, Replace missing support for the Coverage dimension, and Add matched counterexamples for the Context dimension. An execution-constraint card keeps the training-step budget equal to the baseline.}
  \label{fig:repair-plan-view}
\end{figure*}

Clicking \textit{Repair} opens a draft plan for the accepted insights (\autoref{fig:repair-plan-view}).
Users check the \textit{MATCH}/\textit{EXCLUDE} conditions and constituent slice scopes for each change, then inspect replacement sources and selection constraints in the adjustment details.
This connects a repair direction, such as improving support, to the training examples eligible for replacement or retrieval.
Users review these edits against the training budget and permitted performance loss.

Users can remove an insight from repair planning while preserving its underlying slices and evidence.
\textit{Extract PDF Report} exports the accepted insights, evidence, and proposed actions for execution and evaluation.

\subsection{Implementation Details}
\label{sec:interface-implementation}

\tool is a web application (Vue 3 + TypeScript frontend, Python FastAPI backend) with a shared audit state in a Pinia store and history-based undo/redo.
Direct-manipulation updates apply optimistically, while expensive computations---graph propagation, slice discovery, and nearest-neighbor retrieval---run asynchronously and only after an explicit request (\textit{Update Graph} or a new discovery run).
Their outputs are cached as immutable backend artifacts, so re-sorting the \textit{Slice Matrix}, reopening a \textit{Detail View}, changing \textit{Insight} focus, or editing the \semanticlabel{plan}{Repair Plan} reuses prior results without recomputation.
Cross-view actions preserve the active target and \textit{Slice ID}, keeping interaction responsive while maintaining a consistent audit state.
\autoref{appendix:llm-prompts} provides the LLM prompt templates, call settings, and output validation checks.

\section{Case Studies}
\label{sec:case-studies}

We present three cases in which ML experts use \tool{} to investigate image, audio, and text classification errors, connecting slice diagnosis to training data changes and assessing results against their validation objectives.

\subsection{Case 1: Facial Attribute Recognition}
\label{sec:image-case-study}

A computer vision expert investigates missed blond hair predictions on CelebA~\cite{liu2015faceattributes}, prioritizing recall while monitoring precision.
In the \textit{Intent Bar} (\hyperref[fig:system-interface-overview]{\autoref*{fig:system-interface-overview}A}), the expert confirms beard and eyeglasses mappings against image examples.
The \textit{Feature Graph} (\hyperref[fig:system-interface-overview]{\autoref*{fig:system-interface-overview}B}) exposes related candidate attributes around these seeds, extending discovery beyond the two initial concerns.
In the \textit{Slice Matrix} (\hyperref[fig:system-interface-overview]{\autoref*{fig:system-interface-overview}C}), a \textit{Big Nose = Yes, 5 o\textquotesingle clock Shadow = No, Attractive = No} conjunction draws attention with validation recall of 62.60\%, versus 81.81\% in \textit{All Data}.

Opening its \textit{Detail View} (\hyperref[fig:system-interface-overview]{\autoref*{fig:system-interface-overview}D}), the expert marks two images with label concerns in \textit{Case Review}, anchoring a \textit{Quality} search for similar unreliable training examples.
Inspecting \textit{Coverage} also reveals low local training density for 34.4\% of the slice's validation examples, versus 20.0\% overall.
The expert also retains a \textit{Context} hypothesis for checking training composition.
Returning to the beard slice, the expert judges its support sufficient despite lower recall; little training--validation association difference further narrows its diagnosis to \textit{Quality}.

In the \textit{Insight} panel (\hyperref[fig:system-interface-overview]{\autoref*{fig:system-interface-overview}E}), these diagnoses distinguish the beard slice's label concerns from the conjunction's broader repair needs.
The expert selects the latter in \textit{Repair Plan} (\hyperref[fig:system-interface-overview]{\autoref*{fig:system-interface-overview}F}), reviewing replacements for unreliable labels, sparse support, and training--validation association differences while retaining beard and eyeglasses slices for additional evaluation.
After applying the plan and retraining, test recall rises from 79.89\% to 87.33\% overall and by 13.48 percentage points in the conjunction, with a precision decrease of 17.74 percentage points in that conjunction (\autoref{tab:case-image}).
The expert accepts this tradeoff to recover missed positives.

\begin{table}[t]
\centering
\caption{Blond hair recognition on CelebA before and after data replacement.}
\label{tab:case-image}
\small
\setlength{\tabcolsep}{3pt}
\begin{tabular}{@{}l@{}r@{}r@{}r@{}r@{}}
\toprule
& \multicolumn{2}{c}{Val} & \multicolumn{2}{c}{Test} \\
\cmidrule(lr){2-3}\cmidrule(l){4-5}
\makebox[0.38\columnwidth][l]{Model} & \makebox[0.11\columnwidth][r]{Prec.} & \makebox[0.20\columnwidth][r]{Recall\,\makebox[22pt]{}} & \makebox[0.11\columnwidth][r]{Prec.} & \makebox[0.20\columnwidth][r]{Recall\,\makebox[22pt]{}} \\
\midrule
\multicolumn{5}{@{}p{\columnwidth}@{}}{\textit{All Data}} \\
\makebox[0.38\columnwidth][l]{ResNet-50} & \makebox[0.11\columnwidth][r]{\textbf{86.72}} & \makebox[0.20\columnwidth][r]{81.81\,\makebox[22pt]{}} & \makebox[0.11\columnwidth][r]{\textbf{85.34}} & \makebox[0.20\columnwidth][r]{79.89\,\makebox[22pt]{}} \\
\makebox[0.38\columnwidth][l]{ResNet-50 (\tool{})} & \makebox[0.11\columnwidth][r]{81.65} & \makebox[0.20\columnwidth][r]{\textbf{87.66}\,\makebox[22pt][l]{\textsubscript{\textcolor[HTML]{176B3A}{\(\uparrow 5.86\)}}}} & \makebox[0.11\columnwidth][r]{79.26} & \makebox[0.20\columnwidth][r]{\textbf{87.33}\,\makebox[22pt][l]{\textsubscript{\textcolor[HTML]{176B3A}{\(\uparrow 7.44\)}}}} \\
\addlinespace[4pt]
\multicolumn{5}{@{}p{\columnwidth}@{}}{\textit{Big Nose = Yes}, \textit{5 o\textquotesingle clock Shadow = No}, \textit{Attractive = No}} \\
\makebox[0.38\columnwidth][l]{ResNet-50} & \makebox[0.11\columnwidth][r]{\textbf{78.57}} & \makebox[0.20\columnwidth][r]{62.60\,\makebox[22pt]{}} & \makebox[0.11\columnwidth][r]{\textbf{80.77}} & \makebox[0.20\columnwidth][r]{70.79\,\makebox[22pt]{}} \\
\makebox[0.38\columnwidth][l]{ResNet-50 (\tool{})} & \makebox[0.11\columnwidth][r]{62.91} & \makebox[0.20\columnwidth][r]{\textbf{77.24}\,\makebox[22pt][l]{\textsubscript{\textcolor[HTML]{176B3A}{\(\uparrow 14.63\)}}}} & \makebox[0.11\columnwidth][r]{63.03} & \makebox[0.20\columnwidth][r]{\textbf{84.27}\,\makebox[22pt][l]{\textsubscript{\textcolor[HTML]{176B3A}{\(\uparrow 13.48\)}}}} \\
\addlinespace[4pt]
\multicolumn{5}{@{}p{\columnwidth}@{}}{\textit{No Beard = No}} \\
\makebox[0.38\columnwidth][l]{ResNet-50} & \makebox[0.11\columnwidth][r]{\textbf{69.44}} & \makebox[0.20\columnwidth][r]{49.02\,\makebox[22pt]{}} & \makebox[0.11\columnwidth][r]{\textbf{57.14}} & \makebox[0.20\columnwidth][r]{36.36\,\makebox[22pt]{}} \\
\makebox[0.38\columnwidth][l]{ResNet-50 (\tool{})} & \makebox[0.11\columnwidth][r]{57.38} & \makebox[0.20\columnwidth][r]{\textbf{68.63}\,\makebox[22pt][l]{\textsubscript{\textcolor[HTML]{176B3A}{\(\uparrow 19.61\)}}}} & \makebox[0.11\columnwidth][r]{34.00} & \makebox[0.20\columnwidth][r]{\textbf{51.52}\,\makebox[22pt][l]{\textsubscript{\textcolor[HTML]{176B3A}{\(\uparrow 15.15\)}}}} \\
\addlinespace[4pt]
\multicolumn{5}{@{}p{\columnwidth}@{}}{\textit{Eyeglasses = Yes}} \\
\makebox[0.38\columnwidth][l]{ResNet-50} & \makebox[0.11\columnwidth][r]{\textbf{74.29}} & \makebox[0.20\columnwidth][r]{50.00\,\makebox[22pt]{}} & \makebox[0.11\columnwidth][r]{\textbf{77.78}} & \makebox[0.20\columnwidth][r]{56.45\,\makebox[22pt]{}} \\
\makebox[0.38\columnwidth][l]{ResNet-50 (\tool{})} & \makebox[0.11\columnwidth][r]{50.75} & \makebox[0.20\columnwidth][r]{\textbf{65.38}\,\makebox[22pt][l]{\textsubscript{\textcolor[HTML]{176B3A}{\(\uparrow 15.38\)}}}} & \makebox[0.11\columnwidth][r]{68.25} & \makebox[0.20\columnwidth][r]{\textbf{69.35}\,\makebox[22pt][l]{\textsubscript{\textcolor[HTML]{176B3A}{\(\uparrow 12.90\)}}}} \\
\bottomrule
\end{tabular}
\end{table}

\subsection{Case 2: Speech Emotion Recognition}
\label{sec:audio-case-study}

\begin{figure*}[tbp]
  \centering
  \includegraphics[width=\textwidth]{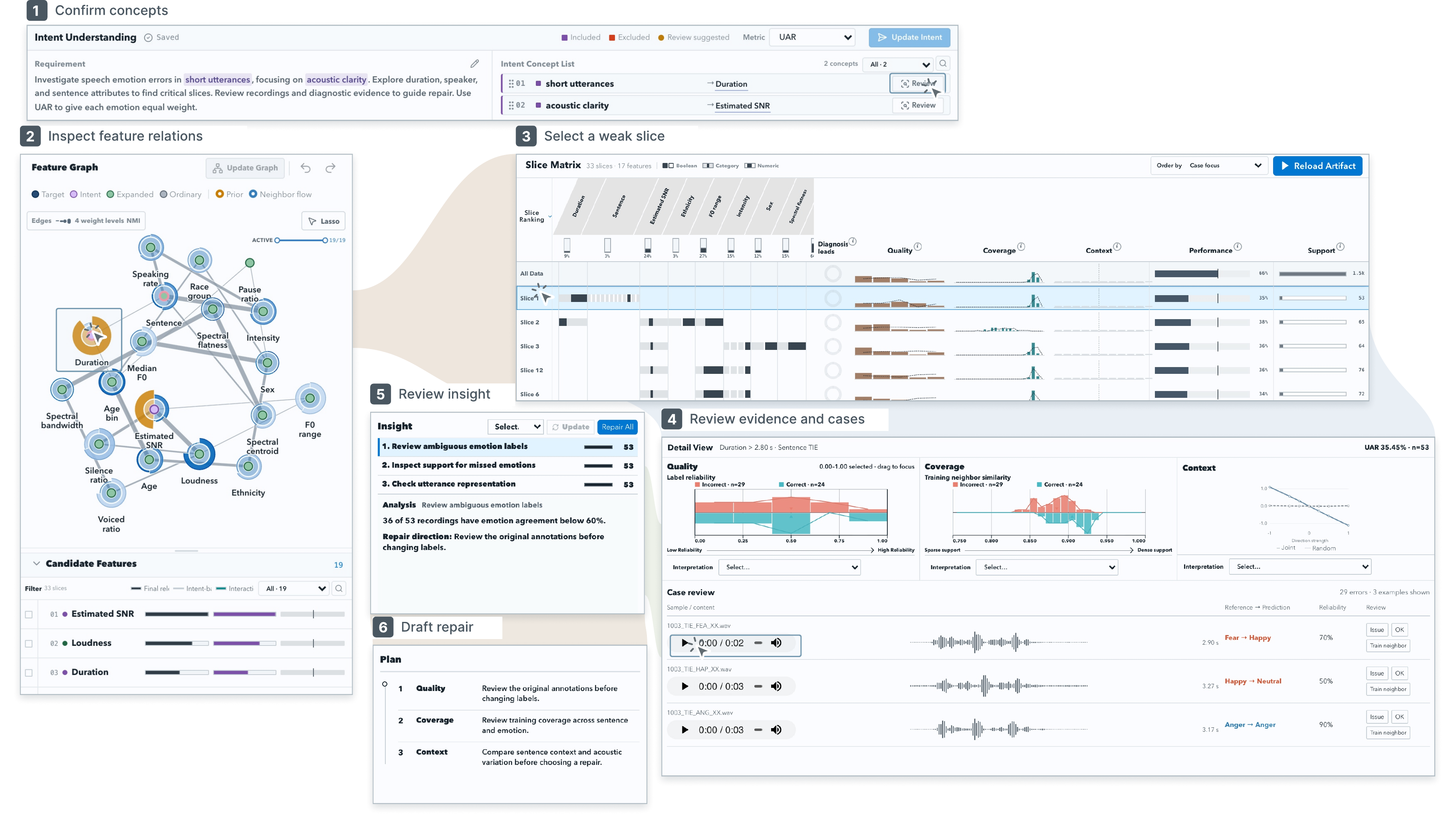}
  \caption{Speech emotion validation on CREMA-D, reconstructed from validation data as a montage of component states. The numbered steps show intent grounding (1), attribute exploration (2), slice selection (3), recording and diagnostic review (4), insight review (5), and repair planning (6). The selected slice contains long utterances of sentence TIE; cursor marks indicate interaction targets.}
  \Description{Six cropped SliceTune components connected by pale expansion regions. The Intent Bar spans the top, the Feature Graph is on the left, and the Slice Matrix is at the upper right. Below the matrix, the Detail View shows diagnostic distributions, a context response curve, and three playable recordings. Insight and Repair Plan occupy the middle column. The selected validation slice has 53 recordings and UAR of 35.45 percent. Numbered labels 1 through 6 identify the components and mouse cursors mark the controls used in the illustrated sequence.}
  \label{fig:case-audio-workflow}
\end{figure*}

A speech emotion expert investigates recognition errors on CREMA-D~\cite{cao2014cremad}, using unweighted average recall (UAR) to weight emotions equally.
In the \textit{Intent Bar} (\hyperref[fig:case-audio-workflow]{\autoref*{fig:case-audio-workflow}(1)}), the expert grounds a concern about short utterances in duration and acoustic descriptors.
Discovery yields short utterances with intermediate estimated signal-to-noise ratios, and unspecified intensity with high spectral flatness.
Exploring sentence and intensity attributes in the \textit{Feature Graph} (\hyperref[fig:case-audio-workflow]{\autoref*{fig:case-audio-workflow}(2)}) also surfaces long utterances of sentence TIE, which the expert retains beyond the original duration concern.
The \textit{Slice Matrix} (\hyperref[fig:case-audio-workflow]{\autoref*{fig:case-audio-workflow}(3)}) aligns their conditions and performance, allowing the expert to retain both short utterance failures and the unexpected long utterance slice for diagnosis.

In the \textit{Detail View} (\hyperref[fig:case-audio-workflow]{\autoref*{fig:case-audio-workflow}(4)}), the expert listens to correctly and incorrectly classified recordings, comparing intended labels and annotator agreement.
Ambiguous emotions motivate \textit{Quality} replacements; clearly expressed emotions missed by the model instead lead the expert to inspect nearby training examples in \textit{Coverage} and seek more varied support.
For sentence TIE, the expert examines sentence--emotion associations in \textit{Context} and retains a redistribution hypothesis.

The \textit{Insight} panel (\hyperref[fig:case-audio-workflow]{\autoref*{fig:case-audio-workflow}(5)}) separates this hypothesis from annotation and support concerns, preserving different reasons for changing the training examples.
The expert reviews these directions together in \textit{Repair Plan} (\hyperref[fig:case-audio-workflow]{\autoref*{fig:case-audio-workflow}(6)}): less ambiguous recordings, more varied support, and revised sentence--emotion representation.
After applying the plan and retraining, test UAR improves by 7.24--7.89 percentage points across the three slices and from 60.74\% to 64.13\% overall (\autoref{tab:case-audio}).

\begin{table}[t]
\centering
\caption{Speech emotion recognition on CREMA-D before and after data replacement.}
\label{tab:case-audio}
\small
\setlength{\tabcolsep}{3pt}
\begin{tabular}{@{}l@{}r@{}r@{}r@{}r@{}}
\toprule
\makebox[0.38\columnwidth][l]{Model} & \makebox[0.155\columnwidth][r]{Acc. $\uparrow$} & \makebox[0.155\columnwidth][r]{Prec. $\uparrow$} & \makebox[0.155\columnwidth][r]{UAR $\uparrow$} & \makebox[0.155\columnwidth][r]{F1 $\uparrow$} \\
\midrule
\multicolumn{5}{@{}p{\columnwidth}@{}}{\textit{All Data}\hfill $n=1\,552$} \\
\makebox[0.38\columnwidth][l]{ResNet-18} & \makebox[0.155\columnwidth][r]{61.08} & \makebox[0.155\columnwidth][r]{61.52} & \makebox[0.155\columnwidth][r]{60.74} & \makebox[0.155\columnwidth][r]{60.68} \\
\makebox[0.38\columnwidth][l]{ResNet-18 (\tool{})} & \makebox[0.155\columnwidth][r]{\textbf{64.24}} & \makebox[0.155\columnwidth][r]{\textbf{64.71}} & \makebox[0.155\columnwidth][r]{\textbf{64.13}} & \makebox[0.155\columnwidth][r]{\textbf{63.97}} \\
\addlinespace[4pt]
\multicolumn{5}{@{}p{\columnwidth}@{}}{\textit{Duration = Short, Estimated SNR = Intermediate}\hfill $n=184$} \\
\makebox[0.38\columnwidth][l]{ResNet-18} & \makebox[0.155\columnwidth][r]{48.91} & \makebox[0.155\columnwidth][r]{49.67} & \makebox[0.155\columnwidth][r]{47.85} & \makebox[0.155\columnwidth][r]{48.29} \\
\makebox[0.38\columnwidth][l]{ResNet-18 (\tool{})} & \makebox[0.155\columnwidth][r]{\textbf{56.52}} & \makebox[0.155\columnwidth][r]{\textbf{56.91}} & \makebox[0.155\columnwidth][r]{\textbf{55.74}} & \makebox[0.155\columnwidth][r]{\textbf{55.87}} \\
\addlinespace[4pt]
\multicolumn{5}{@{}p{\columnwidth}@{}}{\textit{Intensity = Unspecified, Spectral flatness = High}\hfill $n=226$} \\
\makebox[0.38\columnwidth][l]{ResNet-18} & \makebox[0.155\columnwidth][r]{51.33} & \makebox[0.155\columnwidth][r]{52.18} & \makebox[0.155\columnwidth][r]{50.62} & \makebox[0.155\columnwidth][r]{50.94} \\
\makebox[0.38\columnwidth][l]{ResNet-18 (\tool{})} & \makebox[0.155\columnwidth][r]{\textbf{58.41}} & \makebox[0.155\columnwidth][r]{\textbf{59.12}} & \makebox[0.155\columnwidth][r]{\textbf{57.86}} & \makebox[0.155\columnwidth][r]{\textbf{58.03}} \\
\addlinespace[4pt]
\multicolumn{5}{@{}p{\columnwidth}@{}}{\textit{Duration = Long, Sentence = TIE}\hfill $n=157$} \\
\makebox[0.38\columnwidth][l]{ResNet-18} & \makebox[0.155\columnwidth][r]{46.50} & \makebox[0.155\columnwidth][r]{47.61} & \makebox[0.155\columnwidth][r]{45.88} & \makebox[0.155\columnwidth][r]{46.28} \\
\makebox[0.38\columnwidth][l]{ResNet-18 (\tool{})} & \makebox[0.155\columnwidth][r]{\textbf{54.14}} & \makebox[0.155\columnwidth][r]{\textbf{55.08}} & \makebox[0.155\columnwidth][r]{\textbf{53.72}} & \makebox[0.155\columnwidth][r]{\textbf{53.94}} \\
\bottomrule
\end{tabular}
\end{table}

\subsection{Case 3: Text Toxicity Classification}
\label{sec:text-case-study}

\begin{figure*}[tbp]
  \centering
  \includegraphics[width=\textwidth]{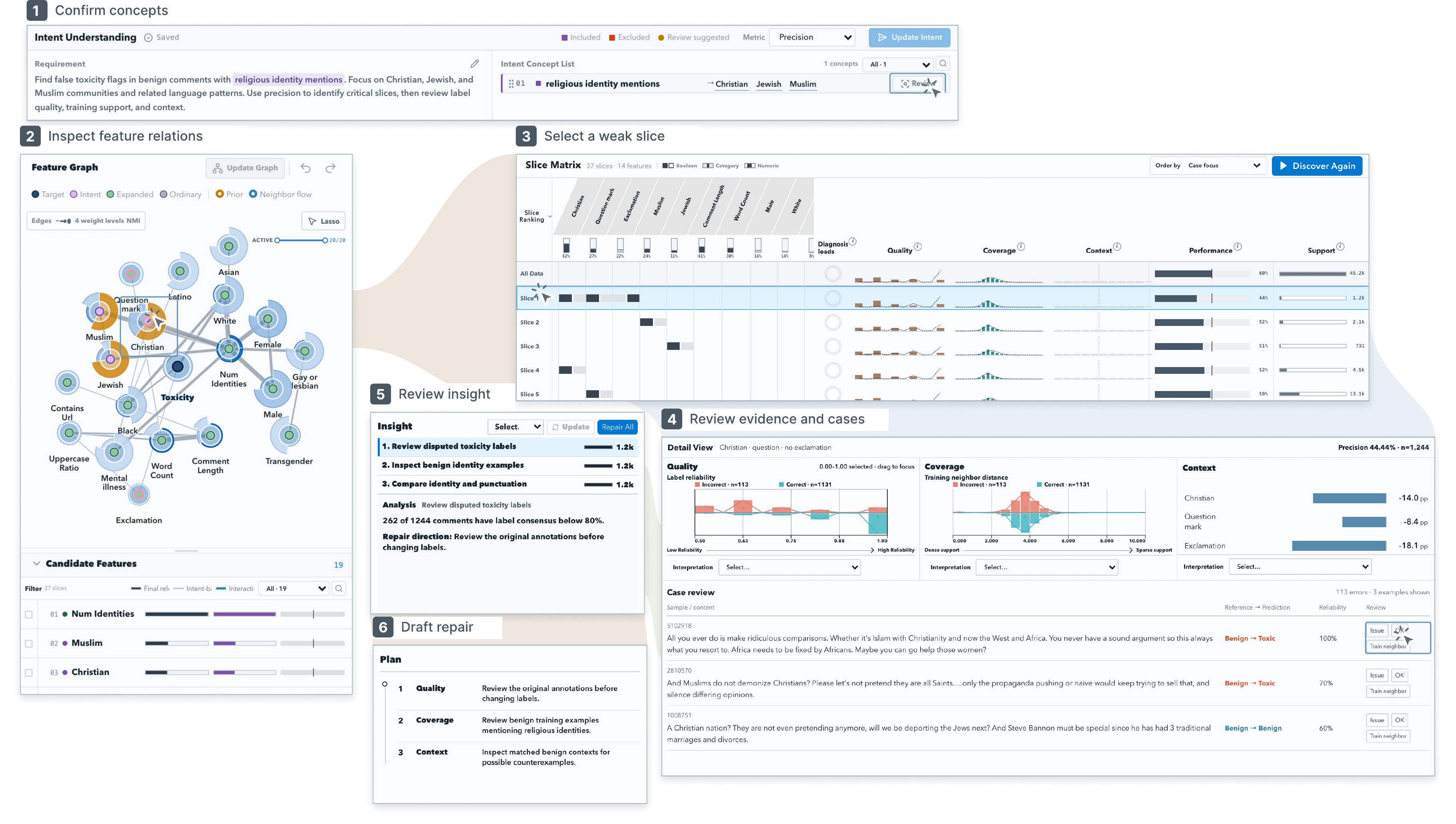}
  \caption{Toxicity validation on CivilComments-WILDS, reconstructed from validation data as a montage of component states. The numbered steps show intent grounding (1), attribute exploration (2), slice selection (3), comment and diagnostic review (4), insight review (5), and repair planning (6). The selected slice combines Christian mentions, a question mark, and no exclamation mark; cursor marks indicate interaction targets.}
  \Description{Six cropped SliceTune components connected by pale expansion regions. The Intent Bar maps religious identity mentions, and the Feature Graph links identity attributes to textual conditions. The Slice Matrix highlights the Christian conjunction. The Detail View shows Quality, Coverage, and Context evidence above three comments with reference labels, predictions, agreement scores, and review controls. Insight and Repair Plan appear between the graph and detail panels. The selected validation slice has 1,244 comments and precision of 44.44 percent. Numbered labels 1 through 6 identify the components and mouse cursors mark interaction targets.}
  \label{fig:case-text-workflow}
\end{figure*}

An ML expert investigates false toxicity flags on benign identity mentions in CivilComments-WILDS~\cite{koh2021wilds}.
In the \textit{Intent Bar} (\hyperref[fig:case-text-workflow]{\autoref*{fig:case-text-workflow}(1)}), the expert grounds this concern in Christian, Muslim, and Jewish mention attributes and prioritizes precision while monitoring recall.
The expert follows connected textual conditions in the \textit{Feature Graph} (\hyperref[fig:case-text-workflow]{\autoref*{fig:case-text-workflow}(2)}) to \textit{Christian mentions with a question mark and no exclamation mark}.
The \textit{Slice Matrix} (\hyperref[fig:case-text-workflow]{\autoref*{fig:case-text-workflow}(3)}) compares this conjunction with the Muslim and Jewish mention slices.
Alongside slice precision, the expert checks toxicity prevalence and false positive rates to assess whether weak scores reflect errors on benign comments.

In the \textit{Detail View} (\hyperref[fig:case-text-workflow]{\autoref*{fig:case-text-workflow}(4)}), the expert reads flagged comments alongside annotator agreement, recording disputed annotations as \textit{Quality} concerns and inspecting training support for clear false positives in \textit{Coverage}.
The Christian conjunction's distributions and condition contrasts are shown in the Text row of \autoref{fig:slice-detail-grid}.
Comparisons in \textit{Context} retain identity cue associations as hypotheses to test through changes in benign representation.

In the \textit{Insight} panel (\hyperref[fig:case-text-workflow]{\autoref*{fig:case-text-workflow}(5)}), the expert reviews the evidence for label concerns and insufficient benign support.
These findings guide acceptance of more reliable replacements and expanded benign representation in \textit{Repair Plan} (\hyperref[fig:case-text-workflow]{\autoref*{fig:case-text-workflow}(6)}), which carries the reviewed conditions into the revised corpus.
After applying the plan and retraining, precision improves by 7.91, 7.85, and 8.77 percentage points in the Muslim, Jewish, and Christian conjunction slices, respectively (\autoref{tab:case-text}).
The expert accepts the corpus after checking the overall recall cost (72.38\% to 72.10\%) alongside the F1 gain (65.59\% to 67.48\%).

\begin{table}[t]
\centering
\caption{Toxicity classification on CivilComments-WILDS before and after data replacement.}
\label{tab:case-text}
\small
\setlength{\tabcolsep}{3pt}
\begin{tabular}{@{}l@{}r@{}r@{}r@{}r@{}}
\toprule
\makebox[0.38\columnwidth][l]{Model} & \makebox[0.155\columnwidth][r]{Acc. $\uparrow$} & \makebox[0.155\columnwidth][r]{Prec. $\uparrow$} & \makebox[0.155\columnwidth][r]{Recall $\uparrow$} & \makebox[0.155\columnwidth][r]{F1 $\uparrow$} \\
\midrule
\multicolumn{5}{@{}p{\columnwidth}@{}}{\textit{All Data}\hfill $n=133\,781$} \\
\makebox[0.38\columnwidth][l]{DistilBERT} & \makebox[0.155\columnwidth][r]{91.36} & \makebox[0.155\columnwidth][r]{59.96} & \makebox[0.155\columnwidth][r]{\textbf{72.38}} & \makebox[0.155\columnwidth][r]{65.59} \\
\makebox[0.38\columnwidth][l]{DistilBERT (\tool{})} & \makebox[0.155\columnwidth][r]{\textbf{91.94}} & \makebox[0.155\columnwidth][r]{\textbf{63.41}} & \makebox[0.155\columnwidth][r]{72.10} & \makebox[0.155\columnwidth][r]{\textbf{67.48}} \\
\addlinespace[4pt]
\multicolumn{5}{@{}p{\columnwidth}@{}}{\textit{Muslim mention = Yes}\hfill $n=6\,204$} \\
\makebox[0.38\columnwidth][l]{DistilBERT} & \makebox[0.155\columnwidth][r]{85.73} & \makebox[0.155\columnwidth][r]{51.83} & \makebox[0.155\columnwidth][r]{\textbf{76.29}} & \makebox[0.155\columnwidth][r]{61.73} \\
\makebox[0.38\columnwidth][l]{DistilBERT (\tool{})} & \makebox[0.155\columnwidth][r]{\textbf{88.62}} & \makebox[0.155\columnwidth][r]{\textbf{59.74}} & \makebox[0.155\columnwidth][r]{75.81} & \makebox[0.155\columnwidth][r]{\textbf{66.82}} \\
\addlinespace[4pt]
\multicolumn{5}{@{}p{\columnwidth}@{}}{\textit{Jewish mention = Yes}\hfill $n=2\,187$} \\
\makebox[0.38\columnwidth][l]{DistilBERT} & \makebox[0.155\columnwidth][r]{88.98} & \makebox[0.155\columnwidth][r]{50.91} & \makebox[0.155\columnwidth][r]{\textbf{69.13}} & \makebox[0.155\columnwidth][r]{58.64} \\
\makebox[0.38\columnwidth][l]{DistilBERT (\tool{})} & \makebox[0.155\columnwidth][r]{\textbf{90.35}} & \makebox[0.155\columnwidth][r]{\textbf{58.76}} & \makebox[0.155\columnwidth][r]{68.92} & \makebox[0.155\columnwidth][r]{\textbf{63.44}} \\
\addlinespace[4pt]
\multicolumn{5}{@{}p{\columnwidth}@{}}{\textit{Christian mention = Yes, Question mark = Yes,}\newline\textit{Exclamation mark = No}\hfill $n=3\,691$} \\
\makebox[0.38\columnwidth][l]{DistilBERT} & \makebox[0.155\columnwidth][r]{90.84} & \makebox[0.155\columnwidth][r]{44.72} & \makebox[0.155\columnwidth][r]{56.93} & \makebox[0.155\columnwidth][r]{50.09} \\
\makebox[0.38\columnwidth][l]{DistilBERT (\tool{})} & \makebox[0.155\columnwidth][r]{\textbf{92.06}} & \makebox[0.155\columnwidth][r]{\textbf{53.49}} & \makebox[0.155\columnwidth][r]{\textbf{57.44}} & \makebox[0.155\columnwidth][r]{\textbf{55.39}} \\
\bottomrule
\end{tabular}
\end{table}

\section{Evaluation}
\label{sec:evaluation}

To evaluate \tool{}, we conducted a within-subjects study with 14 participants and interviews with three experts.
The study compared slice discovery and diagnosis, while the interviews examined evidence interpretation and the use of repair recommendations in model iteration.

We implemented a baseline based on SliceTeller~\cite{zhang2023sliceteller} because it supports slice comparison and selection for model validation.
The baseline uses the same application, CelebA dataset, and model as \tool{}, with a matrix showing slice attributes, sample support, and performance.
The baseline omits \tool's natural language intent grounding, feature exploration guided by user priorities, coordinated diagnostic evidence, and generated insights and repair plans.
We examined their combined contribution through two research questions:
\begin{itemize}
  \item \textbf{RQ1 (Slice Identification)}: To what extent does \tool{} support broader exploration of intent-relevant weak slices within a fixed exploration period?
  \item \textbf{RQ2 (Slice Diagnosis and Repair)}: How does \tool{} support users in forming and scrutinizing diagnostic hypotheses and evaluating generated repair recommendations?
\end{itemize}

\subsection{User Study Method}

\subsubsection{Participants}
\label{sec:participants}

We recruited 14 participants (P1-P14; 9 men, 5 women), aged 19--32, from academia and industry through social media and word of mouth.
They had 1--5 years of ML experience ($M=2.93$, $SD=1.49$); nine had computing or engineering backgrounds, four business or finance, and one design.

\subsubsection{Study Materials and Tasks}
\label{sec:benchmark}

Both conditions used CelebA~\cite{liu2015faceattributes} with 40 binary attributes and a ResNet-18 classifier~\cite{he2016deepresidual} predicting Blond Hair (89.2\% overall test accuracy).
Participants submitted at least three intent-relevant weak slices (Task 1, RQ1), then recorded possible \textit{Quality}, \textit{Coverage}, or \textit{Context} explanations for three identified slices (Task 2, RQ2).
With \tool{}, they also assessed generated insights and repair plans.

\subsubsection{Procedure}
\label{sec:protocol}

Remote Zoom sessions included a 3-minute introduction to the dataset and model, a 5-minute tutorial, and 12 minutes per condition for Tasks 1 and 2, with findings recorded online.
Condition order was counterbalanced, with parallel attribute combinations in the second condition.
A final questionnaire and semi-structured interview took 6 minutes; compensation was a \$25 Amazon gift card.

\subsubsection{Measures and Analysis}
\label{sec:study-measures}
For RQ1, we operationalized exploration breadth using \textit{Quantity}, the number of distinct confirmed slices excluding revoked selections, and \textit{Diversity}, the number of distinct attributes represented in them, merging an attribute and its negation. We compared the 14 paired observations using exact two-sided Wilcoxon signed-rank tests~\cite{wilcoxon1945individual}, averaging tied ranks and excluding zero differences, with Holm correction~\cite{holm1979simple} across the two outcomes (\autoref{tab:discovery-results}).
For RQ2 and interaction experience, participants rated 12 \tool{} statements (\autoref{appendix:questionnaire}) on seven-point Likert scales (1 = strongly disagree, 7 = strongly agree); we report distributions, means, sample SDs, and agreement counts (5--7). We analyzed interview transcripts and open responses using inductive thematic analysis~\cite{braun2006using}, with two authors independently coding and resolving disagreements through discussion and transcript review.

\subsection{User Study Results}
\label{sec:study-results}

\begin{figure*}[tbp]
  \centering
  \captionsetup{skip=0pt}
  \includegraphics[width=\textwidth]{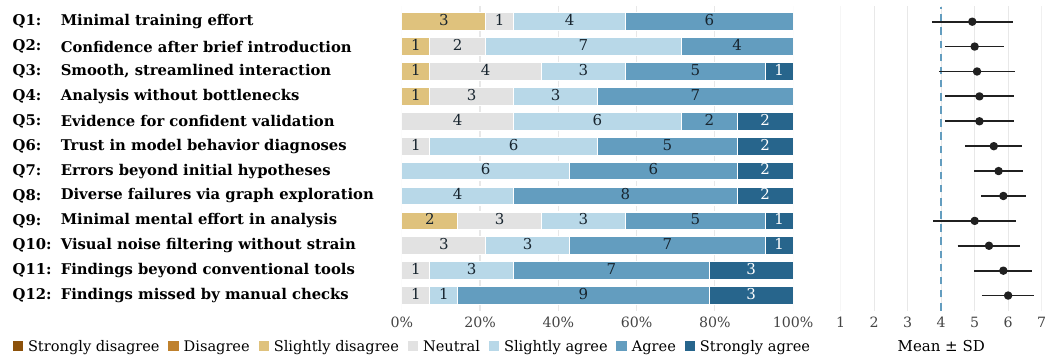}
  \caption{Questionnaire response distributions for \tool{} ($n=14$).
  Labels summarize the questionnaire statements; numbers within bars indicate respondent counts.
  Dots and horizontal lines show means and $\pm1$ SD, with the dashed line marking the neutral score of 4.
  Greater agreement indicates a more favorable assessment.}
  \Description{Twelve horizontal stacked bars in question order, Q1 through Q12.
  All 14 participants answered each item.
  The seven response categories range from strongly disagree to strongly agree.
  No respondent selected strongly disagree or disagree.
  Orange, gray, and blue encode increasing agreement, with respondent counts printed inside nonempty segments.
  An aligned panel on the right shows each item's mean and one sample standard deviation in each direction on the 1 to 7 scale, with a dashed reference line at the neutral score of 4.}
  \label{fig:study-likert}
\end{figure*}

\subsubsection{RQ1: Slice Identification}
\label{sec:results-rq1}

Participants confirmed more slices covering more attributes with \tool{} than with the baseline (both Holm-adjusted $p<.001$; \autoref{tab:discovery-results}).
The mean paired increases were 2.86 slices and 3.29 attributes; \textit{Quantity} increased for 13 participants and was unchanged for one, while \textit{Diversity} increased for all 14.
P11 confirmed three slices in each condition, but covered six attributes with \tool{} versus five with the baseline, illustrating broader attribute coverage even without a higher slice count.
\begin{table}[t]
  \centering
  \caption{Discovery outcomes for 14 participant pairs: means (SD), mean paired differences ($\Delta$; \tool{} minus baseline), and exact $p$ values adjusted across the two outcomes using Holm's method ($p_{\mathrm{adj}}$).}
  \label{tab:discovery-results}
  \normalsize
  \setlength{\tabcolsep}{3pt}
  \begin{tabular*}{\columnwidth}{@{\extracolsep{\fill}}lcccc@{}}
    \toprule
    Measure & \tool{} & Baseline & $\Delta$ & $p_{\mathrm{adj}}$ \\
    \midrule
    \textit{Quantity} & 5.14 (2.14) & 2.29 (0.91) & +2.86 & $.00024^{***}$ \\
    \textit{Diversity} & 7.36 (2.73) & 4.07 (1.33) & +3.29 & $.00024^{***}$ \\
    \bottomrule
  \end{tabular*}
  \par\smallskip
  \begin{minipage}{\columnwidth}
    \footnotesize
    \textit{Quantity} counts confirmed slices; \textit{Diversity} counts distinct attributes.
    Both two-sided Wilcoxon tests yield $W=0$ and paired rank-biserial $r_{\mathrm{rb}}=1.00$, favoring \tool{}.
    The tests use 13 nonzero pairs for \textit{Quantity} and 14 for \textit{Diversity}; means and SD use all 14 pairs.
    $^{***}p_{\mathrm{adj}}<.001$.
  \end{minipage}
\end{table}

All 14 participants agreed that \tool{} helped them discover diverse failure patterns (Q8) and errors beyond their initial hypotheses (Q7).
P7's initial intent mentioned only \textit{Eyeglasses}.
In \textit{Feature Graph}, P7 reviewed the suggested \textit{Double Chin} and \textit{Bags Under Eyes} attributes, judged them relevant, and increased their weights.
Combining condition filtering and ranking in \textit{Slice Matrix}, P7 then identified a slice containing all three attributes, with performance below the overall level and a marked \textit{Quality} difference from the reference.
The resulting combination extended the initial intent through attributes that P7 had explicitly reviewed and prioritized, helping them \emph{``discover error patterns beyond my initial hypotheses.''}

Thirteen participants agreed with each statement that their findings would be unattainable with conventional tools (Q11) or missed by routine manual checks (Q12).
P8 linked selection to the accompanying evidence: \emph{``I think you could say that each slice provides metrics and visualizations that help users judge how important it is, making it easier to select slices.''}
P1 requested insights about slices performing well, extending the desired exploration beyond failure cases.

\subsubsection{RQ2: Slice Diagnosis and Recommendation Evaluation}
\label{sec:results-rq2}

\paragraph{Providing evidence for slice diagnosis.}
Ten participants considered the evidence sufficient and four remained neutral (Q5: $M=5.14$, $SD=1.03$).
P6 commented: \emph{``I think the feature graph and the slices in the lower middle part are quite good. They are fairly intuitive, and the charts showing each slice's effect on model training can also give users a lot of information.''}
P11 examined faces with a full beard and a large nose, focusing on the slice's \textit{Coverage} difference from the overall data.
This comparison directed attention from weak performance to a specific diagnostic dimension for further investigation, without establishing the cause of errors.

\paragraph{Supporting diagnostic judgments through cross-checking.}
Thirteen participants trusted the model behavior diagnoses and one remained neutral (Q6: $M=5.57$, $SD=0.85$).
P3 explained: \emph{``It is quite good and helps me cross-check.''}
Trust did not imply evidence sufficiency: nine participants agreed with both items, while all four were neutral about sufficiency nevertheless trusted the diagnoses.
P2 requested stronger evidence, P3 wanted clearer grounds for conclusions, and P7 sought deeper explanations of unfamiliar patterns and sometimes verified them manually.
P8 also requested visualizations suitable for publication, diagnostic reports, and flexible export formats to reduce the work of organizing evidence.
These findings support perceived diagnostic usefulness, without establishing the correctness of root cause explanations or the effectiveness of recommended repairs.

\subsubsection{Learning and Interaction Costs}
\label{sec:results-usability}

Favorable discovery ratings coexisted with more mixed assessments of learning and mental effort.
Ten participants agreed that learning the system required little effort, while three disagreed (Q1); nine reported low mental effort during analysis, while two disagreed (Q9).
P7 requested more practical examples and intuitive guidance for initial use.
P13 described difficulty exploring functions not fully understood during the tutorial and noted that disabled buttons lacked explanatory prompts.
P6 and P12 requested fewer interaction steps, while P3 sought less visual noise.

\subsection{Expert Interviews}
\label{sec:expert-interviews}

We interviewed three experts: an industry algorithm engineer with approximately 10 years of experience in visual analytics and data intelligence (E1), a visualization researcher with approximately 10 years of research experience (E2), and a machine learning researcher specializing in large language model safety with approximately 7 years of machine learning research experience (E3).
They reviewed the diagnostic process, repair plans, and model optimization results, and rated four component groups using a five-point Likert-type usefulness scale (1 = not at all useful, 5 = very useful).
The \textit{Intent Bar} was rated as \textit{Intent Understanding}.
The \textit{Feature Graph} rating included the concept list; the \textit{Insight} and \textit{Repair Plan} panels were rated together as \textit{Insight \& Plan}.
The ratings provide supplementary descriptive information and are reported in \autoref{appendix:expert-ratings}.
Here, we focus on the experts' assessments of diagnostic design, recommendation scrutiny, and practical data repair.

\subsubsection{Coherence of the Diagnostic Design}
\label{sec:expert-diagnostic-information}

E1 and E2 found \textit{Quality}, \textit{Coverage}, and \textit{Context} consistent with their experience of diagnosing data problems and revising training data.
E2 valued \textit{Feature Graph} for integrating information and helping complete an initial intent: \emph{``Some features I may have left out can be added in Feature Graph; this is also a good design.''}
E1 placed less value on feature associations because checking insights against samples in \textit{Slice Matrix} suited his immediate task.
Their assessments distinguished the value of expanding the attributes under investigation from that of inspecting evidence for an existing recommendation.
E2 also identified a tradeoff in the visual design: compactly presenting multiple kinds of information supported integration, but the rich encoding could demand greater learning effort from newcomers and users with less technical experience.

\subsubsection{Scrutinizing Diagnostic Recommendations}
\label{sec:expert-insight-review}

E3 valued \textit{Insight} for consolidating the diagnosis in a readable form, while E1 made acceptance conditional on checking its evidence.
He explained, \emph{``People want to see the conclusions directly, and then work backward from the conclusions to see whether they are reasonable.''}
For a proposed concern about male labels, he envisioned inspecting images, predictions, and the distribution of intent concepts among misclassified samples before accepting the recommendation.
He also cautioned that an asymmetric \textit{Context} distribution did not establish that the asymmetry caused the performance decline.
These comments identified a specific requirement for judging the recommendations: practitioners needed to examine the underlying cases and distinguish observed distribution differences from explanations of model failure.
E1 regarded the preceding views and case review as resources for this scrutiny, rather than treating the generated conclusion alone as sufficient evidence.

\subsubsection{Practicality and Boundaries of Data Repair}
\label{sec:expert-training-value}

E1 valued data replacement because it specified a revised training distribution whose effect could be assessed through model comparison.
E2 similarly found the plan actionable: \emph{``I can adjust the dataset according to its suggestions.''}
E1 envisioned applying a convincing plan, retraining, and importing the updated model for another analysis.
Their feedback placed the proposed data changes within a practical model iteration workflow.
E3 identified a limitation in selecting replacements: although \textit{Quality}, \textit{Coverage}, and \textit{Context} organize diagnostic concerns, their operational measures differ across datasets and modalities.
He proposed incorporating data valuation methods, including influence functions, to better estimate which candidates would benefit the current training task.
His suggestion distinguished identifying a data problem from choosing the most useful replacement samples; the latter remained an opportunity to strengthen the repair strategy.
E2 also recommended validation with larger models and more realistic datasets to assess the approach beyond the demonstrated settings.

\section{Discussion}
\label{sec:discussion}

Drawing on our case studies, user study, and expert interviews, we view slice-based validation as an iterative process in which practitioners articulate an incomplete intent, expand it with data- and model-derived evidence, scrutinize candidate explanations, and test interventions. This perspective yields three implications for interactive model validation. 

\subsection{Design Implications}
\label{sec:design-implications}

\paragraph{Treating Validation Intent as a Revisable Hypothesis.}
A \textit{validation intent} rarely enumerates every condition that may matter. Participants used suggested attributes to extend initial hypotheses, while experts valued \textit{Feature Graph} for completing omitted features. Yet automatic expansion can also move an investigation away from the practitioner's actual goal. Mixed-initiative tools should therefore treat intent as a negotiated object: explain why an attribute is proposed, let users reprioritize or exclude it, and preserve the path from the original intent to added attributes and final slices. Automation can then broaden exploration without silently redefining the validation objective. Systems may further suggest revisions to natural-language intents, but such revisions should remain inspectable and reversible.

\paragraph{Supporting Calibrated Scrutiny of Diagnostic Claims.}
Perceived trust and evidence sufficiency diverged in our study: some participants trusted the diagnoses while remaining neutral about whether the evidence was sufficient. Experts likewise described working backward from a conclusion to inspect samples and distributions, and cautioned that a \textit{Context} difference does not establish the cause of a performance drop. Generated insights should therefore be presented as evidence-backed claims, not final root-cause explanations. Interfaces should link claims to their reference population, distributions, examples, and assumptions; distinguish association from causal explanation; and make alternative references, including well-performing related slices, easy to compare. Because \textit{Quality}, \textit{Coverage}, and \textit{Context} are interpreted relative to a reference, reference selection should be a first-class analytic control. The goal is calibrated reliance, rather than simply greater trust.

\paragraph{Separating Diagnosis from Repair Selection.}
The expert interviews distinguish identifying what may be wrong from deciding which data change is most useful. \textit{Quality}, \textit{Coverage}, and \textit{Context} organize diagnostic concerns, whereas selecting replacement samples may require additional estimates of training value. Experts envisioned applying a change, retraining, and inspecting the updated model. Repair plans should therefore be treated as testable intervention hypotheses rather than prescriptions. Systems can keep diagnostic rationale and intervention choice separable, expose the intended effect and data budget, support before--after comparison, and feed residual failures into the next validation cycle. This makes repair auditable and avoids conflating a plausible explanation with an effective training action.

\subsection{Generalizability}
\label{sec:generalizability}
What transfers across tasks is the structure of the decisions, rather than any particular metric. Across our image, audio, and text cases, users define and expand relevant conditions, compare a candidate slice with a meaningful reference, inspect task-appropriate evidence, and consider an intervention. However, the operational meaning of \textit{Quality}, \textit{Coverage}, and \textit{Context} changes across datasets and modalities. Transfer therefore requires task-specific attributes, representations, reference populations, example inspection, and intervention candidates. Generation or sequential tasks would additionally require redefining the evaluation unit and evidence of failure. We thus view the framework as a reusable diagnostic scaffold, not a plug-and-play measurement scheme.

\subsection{Limitations and Future Work}
\label{sec:limitations}
Although our cases illustrate adaptation across modalities, the controlled study involved 14 participants completing short tasks on CelebA, supplemented by three expert interviews. The results support the combined workflow's ability to broaden exploration and facilitate diagnostic scrutiny, but do not isolate the contribution of individual components or independently establish diagnostic correctness. Because the baseline removed intent grounding, feature exploration, coordinated evidence, and generated recommendations together, component-level comparisons are needed to clarify their respective effects. Longitudinal studies could further examine how practitioners revise \textit{validation intent} across repeated model iterations and whether recommendation scrutiny changes with familiarity.

The repair results similarly demonstrate a feasible workflow rather than the effect of any single intervention. The image case, for example, combines data replacement with GroupDRO continuation, while repair plans may address multiple diagnostic dimensions simultaneously. Matched controls, repeated runs, and comparisons of individual repair actions could better attribute improvements and reveal regressions elsewhere. Expert feedback also suggests separating evidence for diagnosing a problem from criteria for selecting an effective intervention. Data valuation methods could complement \textit{Quality}, \textit{Coverage}, and \textit{Context} when prioritizing replacement candidates under a fixed data budget.

Finally, discovery and repair depend on the available attribute space. Concerns absent from the catalog cannot readily become explicit slices even when recognizable in examples. Future systems could extract candidate attributes, present supporting examples for user verification, and incorporate confirmed concepts into subsequent analysis. Evaluations should examine how extraction errors propagate to downstream decisions, while studies with larger models and more realistic datasets can further assess how the workflow and its evidence representations transfer across settings.

\section{Conclusion}
\label{sec:conclusion}

We presented \tool{}, an interactive system connecting \textit{validation intent} with slice discovery, diagnostic evidence, and training data repair planning.
Its framework grounds concerns in interpretable attributes, incorporates user feedback into the discovery scope, and preserves evidence through intervention planning.
A study with 14 participants found that users confirmed more slices spanning more attributes than with a simplified baseline, while expert interviews identified design value and conditions for scrutinizing recommendations.
Three classification cases illustrated how diagnostic judgments can guide data changes whose outcomes are assessed against the original objective and performance tradeoffs.
These findings support viewing validation as revising both the questions investigated and the data interventions tested.

\FloatBarrier
\bibliographystyle{ACM-Reference-Format}
\bibliography{references}

\clearpage
\appendix
\section{Algorithm Details and Parameters}
\MakeLinkTarget[appendix]{section}
\label{appendix:feature-graph}

\paragraph{Priority weights.}
For confirmed attributes $S$ and priority band $j_v\in\{1,\ldots,B\}$, define $q_v=1+\delta(B-j_v)/\max(B-1,1)$ for $v\in S$ and $q_v=0$ otherwise. The seed distribution in \autoref{eq:node-initial-preference} is
\[ s_v=\omega\mathbf 1[v=t]+(1-\omega)\frac{q_v}{\sum_{u\in S}q_u}, \]
where $t\notin S$ is the fixed prediction target. Parameter values are collected in \autoref{tab:graph-config}.

\paragraph{Pairwise edge signals.}
\textit{Spurious Correlations (SC)} uses training attribute normalized mutual information.
For \textit{Attribute Imbalance (AI)}, the training distribution of $B$ conditional on $A=a$ gives
\begin{multline}
\text{AI}_{A\to B}=\max_a\biggl[\tfrac12\left(1-\frac{H(P(B\mid A=a))}{\log|\mathcal Y_B|}\right)\\
+\tfrac12\left(\max_b P(B=b\mid A=a)-\min_b P(B=b\mid A=a)\right)\biggr],
\end{multline}
where $\mathcal Y_B$ is the value domain of $B$.
\textit{Attribute Generalization (AG)} weights conditional validation frequencies by training rarity:
\[ \text{AG}_{A\to B}=\max_a\sum_b\max\!\left(0,1-\frac{n_{a,b}^{\text{train}}}{n_{\text{ref}}}\right)\frac{n_{a,b}^{\text{val}}}{\sum_{b'}n_{a,b'}^{\text{val}}}, \]
where $n_{\text{ref}}=\max(1,\lceil n_{\text{train}}\,s_{\min}\rceil)$ and $s_{\min}$ is the minimum support ratio. Both AI and AG take the larger directional score.
The support factor in \autoref{eq:feature-edge-weight} is $F_{A,B}=\min(1,\max_{a,b}n_{a,b}^{\text{val}}/n_{\min})$, where $n_{\min}=\lceil N_{\text{val}}s_{\min}\rceil$.

\begin{table}[htbp]
  \centering\footnotesize
  \setlength{\tabcolsep}{4pt}
  \caption{Default \textit{Feature Graph} and slice discovery parameters.}
  \label{tab:graph-config}
  \begin{tabular}{@{}lll@{}}
    \toprule
    Component & Parameter & Value \\
    \midrule
    Intent init. & $\delta,\omega,\mu$ & 0.75, 0.35, 0.75 \\
    Edge combine & $\lambda,\gamma,\theta$ & 0.8, 0.7, 0.9 \\
    Active edge score threshold & $\tau_a$ & 0.25 \\
    Max active edges/node & & 20 \\
    Feedback biases & \textit{Star}, \textit{Promote}, \textit{Pin}, \textit{Demote} & 0.5, 1, 5, $-1$ \\
    PPR & $\alpha$, tol, iter & 0.25, $10^{-8}$, 100 \\
    Discovery scope & $K$ & 20 \\
    Online update & $\eta_+,\eta_-$, logit clip & 0.7, 0.3, $\pm4.595$ \\
    Negative discovery signal & & $-0.2$ \\
    Numeric bins & & 3 \\
    \midrule
    Slice discovery & min support ratio & 0.05 \\
    & min absolute gap & 0.05 \\
    & max $p$-value & 0.05 \\
    & gap reference $\Delta_{\text{ref}}$ & 0.20 \\
    & max conjunction size & 3 \\
    & redundancy tolerance & 0.10 \\
    & permutation iterations & 256 \\
    & top-$K$ raw & 100 \\
    \bottomrule
  \end{tabular}
\end{table}

\section{Task Specific Diagnostic Measures}
\MakeLinkTarget[appendix]{section}
\label{appendix:diagnostic-measures-appendix}
\autoref{tab:diagnostic-evidence} summarizes the diagnostic measures and reference populations used across the three validation tasks.

\begin{table*}[tbp]
  \centering\small
  \caption{Diagnostic measures and reference populations by task.}
  \label{tab:diagnostic-evidence}
  \begin{tabularx}{\textwidth}{@{}l X X X@{}}
    \toprule
    Task & \textit{Quality} & \textit{Coverage} & \textit{Context} \\
    \midrule
    CelebA & Fraction flagged for label review and difficulty tail rates; reference: all validation images. & CLIP distance to nearest training examples and unique identity / slice size; reference: training set. & Recall difference between cohorts differing in one condition; reference: matched controls. \\
    CivilComments & Label consensus and disputed/invalid comment fraction; reference: all validation comments. & Training distance and duplicate/near-duplicate ratio within identity cohorts; reference: training set. & Precision difference between cohorts differing in one condition; reference: matched cohorts. \\
    CREMA-D & Agreement between intended emotion and listener judgments; reference: all validation clips. & Similarity to training recordings and speaker/support concentration; reference: training set. & Change in mean true class probability under joint versus random directions; reference: matched clips. \\
    \bottomrule
  \end{tabularx}
\end{table*}

\section{Supplementary Evaluation Materials}

\subsection{User Study Questionnaire}
\MakeLinkTarget[appendix]{subsection}
\label{appendix:questionnaire}
Participants rated the following statements from 1 (strongly disagree) to 7 (strongly agree).

\begin{enumerate}[leftmargin=*,noitemsep]
\item Learning to operate the system effectively required minimal training effort.
\item I felt confident navigating the system's core features after a brief introduction.
\item Interacting with the system was smooth and required no unnecessary steps.
\item I could carry out my intended analysis without interaction bottlenecks.
\item The system provided sufficient evidence for confident validation.
\item I trust the model-behavior diagnoses rather than relying on intuition.
\item The exploration mechanism helped me uncover errors beyond my initial hypotheses.
\item Graph-based spillover surfaced diverse failure patterns.
\item Identifying and validating failures demanded minimal mental effort.
\item The visual interface filtered noise without cognitive strain.
\item Without assisted exploration, I would not have found these slices with baseline tools.
\item The surfaced slices are non-obvious and hidden during routine checks.
\end{enumerate}

\subsection{Expert Usefulness Ratings}
\MakeLinkTarget[appendix]{subsection}
\label{appendix:expert-ratings}
The three experts rated four component groups; response counts are reported without a composite score or inferential test.

\begin{table}[t]
  \centering\small
  \caption{Expert usefulness ratings as response counts ($n=3$; 1 = not at all useful, 5 = very useful).}
  \label{tab:expert-ratings}
  \begin{tabular}{lccccc}
    \toprule
    Component group & 1 & 2 & 3 & 4 & 5 \\
    \midrule
    \textit{Intent Understanding} & 0 & 0 & 1 & 1 & 1 \\
    \textit{Feature Graph} (incl.\ concept list) & 0 & 0 & 2 & 1 & 0 \\
    \textit{Slice Matrix} & 0 & 0 & 1 & 2 & 0 \\
    \textit{Insight \& Plan} & 0 & 0 & 0 & 1 & 2 \\
    \bottomrule
  \end{tabular}
\end{table}

\section{LLM Prompt Templates}
\MakeLinkTarget[appendix]{section}
\label{appendix:llm-prompts}

Provider alias: \code{deepseek-chat}; temperature: 0; output limit: 1,800 tokens; response format: JSON object. \autoref{tab:llm-validation} summarizes output validation checks and fallback handling.

\begin{promptcard}{PROMPT D.1 \textperiodcentered{} INTENT-DRAFTING}
\begin{promptseg}{promptsysbg}
{\bfseries\scriptsize\color{promptblue} SYSTEM ROLE}\\[1pt]
{\footnotesize Produce an uncommitted intent draft for a model-audit interface. The prediction target is fixed and must not be returned or changed. Extract each distinct user concept once, ground it only to supplied catalog IDs, and preserve the original mention. Use only allowed metric IDs; return at most six ordered candidates per concept. Return JSON only.}
\end{promptseg}
\begin{promptseg}{promptinputbg}
{\bfseries\scriptsize\color{brown!70!black} RUNTIME INPUT}\\[1pt]
{\footnotesize
Dataset: \code{dataset\_id}\\[1pt]
Fixed target: \code{target\_feature\_id}\\[1pt]
Allowed metrics: \code{metric\_ids}\\[1pt]
Feature catalog:\\[1pt]
\hspace*{6pt}\code{feature\_id}, display name, description, aliases, domain\\[1pt]
User requirement: \code{raw\_requirement}
}
\end{promptseg}
\begin{promptseg}{promptoutbg}
{\bfseries\scriptsize\color{green!50!black} OUTPUT FORMAT}\\[1pt]
{\footnotesize
\code{metric.id}: allowed metric id or null; \code{metric.evidence}: short original phrase\\[1pt]
\code{concepts[]}:\\[1pt]
\hspace*{6pt}\code{mention}, \code{rank},\\[1pt]
\hspace*{6pt}\code{role}, \code{evidence}\\[1pt]
\hspace*{6pt}\code{candidates[]}: \code{id}, \code{confidence}\\[1pt]
\code{unmatched[]}: mention strings that could not be grounded
}
\end{promptseg}
\end{promptcard}

\begin{promptcard}{PROMPT D.2 \textperiodcentered{} INSIGHT-SYNTHESIS}
\begin{promptseg}{promptsysbg}
{\bfseries\scriptsize\color{promptblue} SYSTEM ROLE}\\[1pt]
{\footnotesize Write one concise finding for every supplied candidate in order. Do not change its diagnosis, claim scope, anchor slice, or allowed evidence IDs. Use only supplied observations and numeric facts. Do not introduce causal claims. Each finding must cite at least one allowed evidence ID and state that the evidence is observational. Return JSON only.}
\end{promptseg}
\begin{promptseg}{promptinputbg}
{\bfseries\scriptsize\color{brown!70!black} RUNTIME INPUT}\\[1pt]
{\footnotesize
Candidates: \code{candidate\_id}, \code{diagnosis},\\[1pt]
\hspace*{6pt}\code{claim\_scope}, \code{anchor\_slice}, \code{allowed\_evidence\_ids}\\[1pt]
Evidence: \code{evidence\_id},\\[1pt]
\hspace*{6pt}\code{observation}, \code{numeric\_facts}
}
\end{promptseg}
\begin{promptseg}{promptoutbg}
{\bfseries\scriptsize\color{green!50!black} OUTPUT FORMAT}\\[1pt]
{\footnotesize
\code{findings[]}:\\[1pt]
\hspace*{6pt}\code{candidate\_id}, \code{title}, \code{summary}\\[1pt]
\hspace*{6pt}\code{evidence\_ids[]}: allowed evidence IDs\\[1pt]
\hspace*{6pt}\code{limitations[]}: observational-causality caveats
}
\end{promptseg}
\end{promptcard}

\begin{promptcard}{PROMPT D.3 \textperiodcentered{} REPAIR-TEXT}
\begin{promptseg}{promptsysbg}
{\bfseries\scriptsize\color{promptblue} SYSTEM ROLE}\\[1pt]
{\footnotesize Rewrite each already-computed data adjustment as one compact display sentence. Preserve every selector, operation, and numeric value. Do not add, remove, weaken, or strengthen an operation. Return exactly one string per input item in order. Return JSON only.}
\end{promptseg}
\begin{promptseg}{promptinputbg}
{\bfseries\scriptsize\color{brown!70!black} RUNTIME INPUT}\\[1pt]
{\footnotesize
Adjustments: \code{adjustment\_id}, \code{category},\\[1pt]
\hspace*{6pt}\code{insight\_titles}, \code{data\_selector}, \code{operation}
}
\end{promptseg}
\begin{promptseg}{promptoutbg}
{\bfseries\scriptsize\color{green!50!black} OUTPUT FORMAT}\\[1pt]
{\footnotesize
\code{display\_texts[]}: one compact sentence per adjustment, in input order
}
\end{promptseg}
\end{promptcard}

\begin{table}[b]
  \centering\footnotesize
  \setlength{\tabcolsep}{4pt}
  \caption{Output validation and fallback behavior.}
  \label{tab:llm-validation}
  \begin{tabularx}{\columnwidth}{@{}p{0.23\columnwidth} >{\raggedright\arraybackslash}X >{\raggedright\arraybackslash}X@{}}
    \toprule
    Call & Checks beyond output structure & Failure handling \\
    \midrule
    Intent draft & Catalog/metric IDs, target removal, role/rank validity, confidence bounds & Invalid entries removed; unmatched concepts flagged \\
    Insight synthesis & Evidence IDs, numeric provenance, observational scope and causal language & Invalid findings rejected \\
    Adjustment text & Item count, non-empty strings, length limits & Deterministic wording retained \\
    \bottomrule
  \end{tabularx}
\end{table}

\end{document}